\documentclass[sigconf,nonacm]{acmart}

\usepackage{pvldb}

\renewcommand\vldbdoi{XX.XX/XXX.XX}
\renewcommand\vldbpages{XXX-XXX}
\renewcommand\vldbavailabilityurl{https://github.com/T-Lab/MODA}

\AtBeginDocument{%
  }
\usepackage{array}

\newsavebox\fitbox\newlength\fitsep\newlength\fitov
\newcommand{\fittabular}[4]{%
  \sbox\fitbox{\setlength{\tabcolsep}{0pt}\begin{tabular}{#3}#4\end{tabular}}%
  \setlength{\fitsep}{\dimexpr(#1-\wd\fitbox)/#2\relax}%
  \setlength{\fitov}{\dimexpr\fitsep-0.5pt\relax}%
  \setlength{\tabcolsep}{\fitsep}%
  \begin{tabular}{#3}#4\end{tabular}}
\usepackage[ruled,vlined,linesnumbered]{algorithm2e}
\usepackage{booktabs}
\usepackage{colortbl}
\usepackage{enumitem}
\usepackage{float}
\usepackage{dblfloatfix}
\usepackage{afterpage}
\usepackage{xspace}
\usepackage{needspace}
\usepackage[most]{tcolorbox}
\newtcolorbox{promptbox}[1][]{enhanced,sharp corners,colback=black!2,colframe=black!45,
  boxrule=0.4pt,toprule=0.8pt,bottomrule=0.8pt,leftrule=0pt,rightrule=0pt,
  left=4pt,right=4pt,top=3pt,bottom=3pt,
  colbacktitle=black!10,coltitle=black,fonttitle=\sffamily\bfseries\small,
  toptitle=2pt,bottomtitle=2pt,titlerule=0.4pt,
  segmentation style={black!35,dashed},
  fontupper=\footnotesize\linespread{0.95}\selectfont,
  before upper={\setlength{\parskip}{2pt}\setlength{\parindent}{0pt}},#1}

\newtheoremstyle{modatheory}
  {6pt}{6pt}{\itshape}{\parindent}{\bfseries\scshape}{.}{0.5em}{}
\theoremstyle{modatheory}
\newtheorem{modatheorem}{Theorem}
\theoremstyle{acmplain}

\newtcolorbox{examplebox}[1][]{enhanced, colback=teal!8, frame hidden,
  boxrule=0pt, arc=2mm, left=2mm, right=2mm, top=1.5mm, bottom=1.5mm,
  breakable,#1}

\newcommand{\Ours}{\textsc{Moda}\xspace}

\newcommand{\sd}[1]{\ensuremath{{}_{\pm#1}}}
\definecolor{tablebest}{HTML}{FBE7E9}
\definecolor{tablesummary}{HTML}{E6F0F8}
\definecolor{tableblue}{HTML}{E3EFFA}
\definecolor{tableorange}{HTML}{FFF0DF}
\definecolor{tablegreen}{HTML}{E2F5E2}
\definecolor{tablepurple}{HTML}{EFE3FA}
\definecolor{clusterred}{HTML}{FBE7E9}
\definecolor{clusterblue}{HTML}{E3EFFA}
\newcommand{\tablehl}[2]{%
  {\setlength{\fboxsep}{1pt}%
   \colorbox{#1}{\kern0.5pt\texttt{#2}\kern0.5pt}}}
\newcommand{\clusterhl}[2]{%
  {\setlength{\fboxsep}{1pt}%
   \colorbox{#1}{\kern0.5pt#2\kern0.5pt}}}
\newcommand{\bestcell}[1]{\cellcolor{tablebest}\textbf{#1}}

\begin{document}

\title[Discovering Functional Clusters in Relational Databases with Probabilistic Compatibility]{Discovering Functional Clusters in Relational Databases \\ with Probabilistic Compatibility}

\author{Shiyuan Liu}
\affiliation{%
  \institution{University of Technology Sydney}
  \city{Sydney}
  \country{Australia}}
\email{shiyuan.liu-1@student.uts.edu.au}

\author{Jianwei Wang}
\affiliation{%
  \institution{University of New South Wales}
  \city{Sydney}
  \country{Australia}}
\email{jianwei.wang1@unsw.edu.au}

\author{Xuemin Lin}
\affiliation{%
  \institution{The Chinese University of Hong Kong}
  \city{Shenzhen}
  \country{China}}
\email{xuemin.lin@gmail.com}

\author{Lu Qin}
\affiliation{%
  \institution{University of Technology Sydney}
  \city{Sydney}
  \country{Australia}}
\email{lu.qin@uts.edu.au}

\author{Wenjie Zhang}
\affiliation{%
  \institution{University of New South Wales}
  \city{Sydney}
  \country{Australia}}
\email{wenjie.zhang@unsw.edu.au}

\author{Ying Zhang}
\affiliation{%
  \institution{University of Technology Sydney}
  \city{Sydney}
  \country{Australia}}
\email{ying.zhang@uts.edu.au}

\renewcommand{\shortauthors}{Liu et al.}

\begin{abstract}
Modern relational databases often comprise hundreds or thousands of interrelated tables, making their overall organization difficult to understand.
Functional cluster discovery aims to partition these tables into coherent clusters characterized by shared semantics and strong internal relationships.
Existing methods typically cluster tables by similarity and output a single partition, overlooking the functional compatibility among tables within a cluster and among clusters across granularities.
This is because tables serving the same function often play different roles and are not necessarily similar.
To address these limitations, we propose \Ours, a framework for functional cluster discovery with two phases: \textit{Probabilistic Table-to-Cluster Formation} and \textit{Cluster-to-Tree Organization}.
In the \textit{Table-to-Cluster Formation} phase, we introduce a probabilistic compatibility model to assess whether tables with different roles serve a common function.
Within each candidate cluster, the model infers latent contextual roles and evaluates compatibility by how well these roles jointly explain the tables’ semantic and relational patterns.
In the \textit{Cluster-to-Tree Organization} phase, we use the same compatibility model to organize the discovered clusters into a tree supporting multi-granularity views.
To form each broader view, we adaptively generate compatible pairwise and multiway candidates and select disjoint ones using a greedy weighted set packing algorithm with a per-round approximation guarantee.
Experiments on six relational schemas show that \Ours improves macro-averaged ARI and AMI by \(45\%\) and \(31\%\) over the best baseline.
\end{abstract}

\maketitle

\vldbtopmatter

\begin{figure}[t]
  \centering
  \includegraphics[width=0.98\columnwidth]{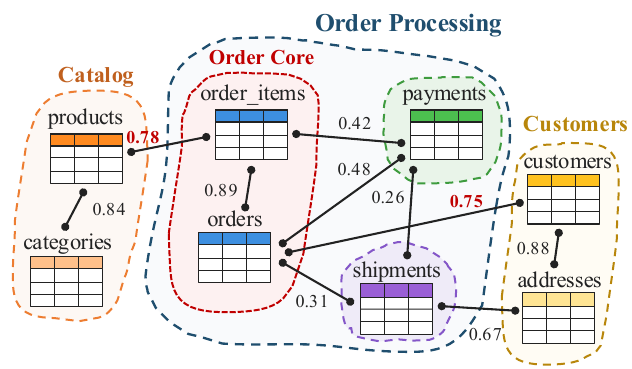}
  \caption{An example of functional clustering in a store schema. Edge labels give pairwise similarity.
    }
  \label{fig:limitations}
\end{figure}

\section{Introduction}
\label{sec:intro}

Relational databases organize application data across many interrelated tables.
Understanding the functional organization of these tables supports query formulation~\citep{jagadish2007making,yang2009summarizing,lian2026coeusbi,tripathi2026tursio,hu2026opensql,daviran2025sql,zhou2026evosql}, schema evolution~\citep{curino2008graceful}, and data integration~\citep{rahm2001survey,liu2026hyperjoin,freire2026semantic,chen2026empowering,wang2025imputation,wang2026errordetection}.
However, enterprise schemas often contain hundreds or thousands of tables with insufficient documentation~\citep{zhang2010multi,linares2016documenting}, and schema growth and evolution~\citep{sjoberg1993quantifying,qiu2013empirical} make their functional organization difficult to identify and costly to maintain manually~\citep{wu2008discovering,yang2011summary,zhang2026atlas}.
Building on prior work~\citep{laskowski2025schuyler}, we study \emph{functional cluster discovery}, which aims to partition the tables of a relational schema into coherent clusters, each containing tables that jointly serve a functional area.

Following prior work~\citep{laskowski2025schuyler}, we characterize a well-formed functional cluster through four soft desiderata: common semantic context, entity-centricity, functional connectivity, and autonomy. 
Specifically, a functional cluster should bring together tables revolving around a common topic, 
group entity tables with their supplementary tables, 
tend to have more foreign-key connections within the cluster than across clusters,
and represent a largely self-contained topic that could serve as a smaller database.

\begin{figure*}[t]
\centering
\input{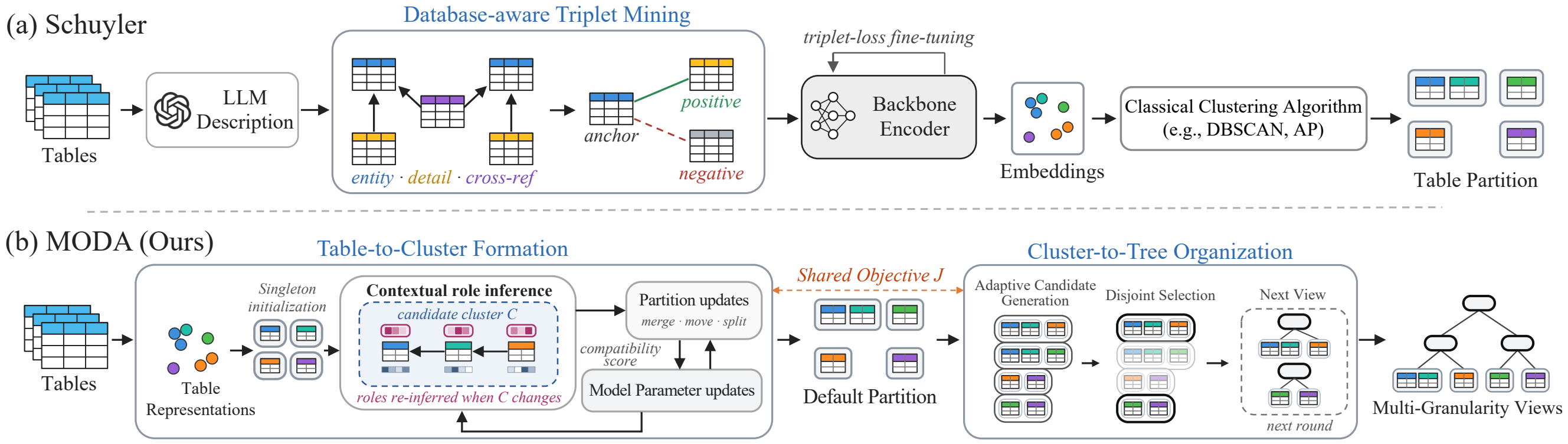}
\caption{
Framework comparison of methods for functional clustering.
}
\label{fig:framework}
\end{figure*}

\begin{examplebox}[beforeafter skip balanced=0.5\baselineskip]
\textbf{Example 1.}
Figure~\ref{fig:limitations} illustrates functional cluster discovery on a store schema.
The blue boundary brings together \texttt{orders}, \texttt{order\_items}, \texttt{payments}, and \texttt{shipments} into an order-processing cluster centered on a common functional topic.
The \texttt{products} and \texttt{categories} tables form a catalog cluster, while \texttt{customers} and \texttt{addresses} form a customer-management cluster.
These largely self-contained clusters together partition the schema by functional area.
\end{examplebox}
Early studies explored how to organize database tables by discovering topical structures and summarizing relational schemas.
iDisc~\citep{wu2008discovering} constructs multiple database representations from schema and instance data, obtains preliminary topical clusterings from them, and aggregates the results through meta-clustering.
Yang et al.~\citep{yang2009summarizing} define table importance through a random walk over the schema graph, construct a distance metric to capture table similarity, and group tables around important representatives using weighted \(k\)-center clustering.
Wang et al.~\citep{wang2012summarizing} identify subject groups through community detection and further organize them into a multi-level navigation structure by hierarchically clustering groups based on data-instance overlap.

More recent work increasingly uses learned table representations to organize database tables.
Existing table-clustering baselines have used node2vec~\citep{grover2016node2vec} to embed foreign-key graphs and pretrained language models~\citep{laskowski2025schuyler} to represent tables.
In the related task of schema inference, TableDC~\citep{rauf2025tabledc} jointly learns table representations and cluster assignment, using a heavy-tailed Cauchy kernel over Mahalanobis distances to measure similarity to cluster centroids.
For taxonomy and conceptual schema inference, EmTT~\citep{wu2025taxonomy} and EmSI~\citep{wu2026conceptual} use embeddings from large language models (LLMs) to group tables by entity type and construct type hierarchies.
Schuyler~\citep{laskowski2025schuyler}, the state-of-the-art baseline, addresses functional clustering through task-specific representation learning: it generates textual descriptions of tables, fine-tunes a language-model encoder using database-aware triplets, and applies affinity propagation (AP)~\citep{frey2007affinity} to the learned similarities. The framework of Schuyler is illustrated in Figure~\ref{fig:framework}(a).

\noindent\textbf{Motivations.}
Although existing approaches have made progress in functional cluster discovery, limitations remain both at a given granularity and across granularities. Specifically:

First, at a given granularity, functional membership depends on how tables with different roles contribute to a common function.
Similarity measures how alike tables are, but tables need not be alike to serve the same functional area. 
Encoding structural and semantic information into table representations does not resolve this mismatch if the clustering criterion still relies on similarity alone rather than evaluating a candidate cluster as a whole.
This motivates evaluating each table assignment in the context of the candidate cluster and the complete partition.
Example~2 illustrates this mismatch between similarity and functional membership.

\begin{examplebox}[beforeafter skip balanced=0.5\baselineskip]
\textbf{Example 2.}
In Figure~\ref{fig:limitations}, 
\texttt{order\_items} is more similar to \texttt{products} in the catalog cluster (0.78) than to \texttt{payments} in its own order-processing cluster (0.42).
Likewise, \texttt{orders} and \texttt{customers} have high similarity (0.75) but belong to the order-processing and customer-management clusters.
Whether \texttt{order\_items} belongs to the order-processing cluster depends on the candidate cluster as a whole, rather than on its similarity to \texttt{products} or \texttt{payments} alone.
\end{examplebox}

Second, across granularities, the functional organization of a relational database can be understood at different levels of detail.
A broader view shows the main functional areas of the overall schema, while a detailed view distinguishes specific functions and their tables.
However, existing methods typically produce a single partition at only one granularity.
In practice, a partition with many clusters may make the overall schema difficult to follow, while one with few clusters may hide distinctions between functions.
Multi-granularity views are therefore needed to support both broad and detailed understanding of the schema.
Example~3 illustrates how existing functional groups can be preserved within a broader view.

\begin{examplebox}[beforeafter skip balanced=0.5\baselineskip]
\textbf{Example 3.}
Figure~\ref{fig:limitations} shows the order-related tables at two granularities.
The red boundary groups \texttt{orders} and \texttt{order\_items} into an order core.
The blue boundary includes this core together with \texttt{payments} and \texttt{shipments}, forming a broader order-processing cluster.
\end{examplebox}

\noindent\textbf{Challenges.}
To better discover functional clusters in the database, two challenges exist below:

\textit{Challenge I: How to effectively cluster tables with diverse, context-dependent roles into compatible clusters?}
Whether tables form a compatible cluster depends on how their diverse roles contribute to a functional area.
However, a table's role cannot be identified from the table alone, because the same table may assume different roles in the context of different candidate clusters. 
Roles therefore cannot be treated as fixed inputs to clustering.
Evaluating a candidate cluster as a whole relies on the roles of its tables, while reassigning tables in turn changes the cluster context that determines those roles.

\textit{Challenge II: How to efficiently organize clusters into multi-granularity views in exponentially large search spaces?}
Organizing clusters into multi-granularity views requires identifying subsets of clusters that serve the same functional area.
However, because a cluster can be considered with various other clusters, candidate subsets form an exponentially large search space as the number of clusters grows.
Exhaustively evaluating the functional compatibility of all subsets is therefore infeasible.
Moreover, even with a smaller set of compatible candidates, overlapping subsets cannot be selected together in the same view.
Choosing one subset thus limits the options for the remaining clusters, making it difficult to search over valid selections efficiently.

\noindent\textbf{Our approach.}
To address these challenges, we propose \Ours, a framework for functional cluster discovery across granularities.
As illustrated in Figure~\ref{fig:framework}(b), it proceeds in two phases: \textit{Probabilistic Table-to-Cluster Formation} discovers a default partition, and \textit{Cluster-to-Tree Organization} organizes the resulting clusters into progressively broader functional views.

To address Challenge~I, in the \textit{Table-to-Cluster Formation} phase, we formulate a probabilistic compatibility model that assesses whether tables with different roles jointly serve a common function by measuring how likely their observed semantic and structural patterns are when they belong to the same cluster.
It uses latent contextual roles to capture the semantic and structural differences among tables, with each role defined relative to the other cluster members and re-estimated as cluster membership changes.
We derive a probabilistic objective from this model to evaluate complete partitions, balancing how well each partition explains the observed patterns against model flexibility.
We optimize this objective by alternating between local partition updates and model parameter updates to obtain the default partition.

To address Challenge~II, the \textit{Cluster-to-Tree Organization} phase organizes the default clusters into a tree that supports multi-granularity views.
To limit the candidate search, we use the same probabilistic objective to identify compatible pairs and selectively extend them into multiway candidates.
Because these candidates may overlap, finding an optimal disjoint selection amounts to a weighted set packing problem, whose NP-hardness motivates us to develop a greedy algorithm.
Successive rounds produce broader views while preserving finer functional groups for expansion.

\noindent\textbf{Contributions.}
The main contributions are as follows:
\begin{itemize}[leftmargin=10pt, topsep=1pt]
\item We propose \Ours, a framework for functional cluster discovery
across granularities that unifies \textit{Table-to-Cluster Formation}
and \textit{Cluster-to-Tree Organization} under a shared probabilistic compatibility objective rather than similarity alone.
\item In the \textit{Table-to-Cluster Formation} phase, we introduce a probabilistic compatibility model to assess whether tables jointly serve a common function, using latent contextual roles to explain their semantic and relational patterns.
\item In the \textit{Cluster-to-Tree Organization} phase, we develop an algorithm to construct a tree supporting multi-granularity views by adaptively generating candidate combinations and selecting disjoint ones through greedy weighted set packing. 
\item Experiments on six schemas show that \Ours improves macro-averaged ARI and AMI by 45\% and 31\%, respectively, over the strongest baseline, with further evaluation of functional views.
\end{itemize}

\section{Preliminaries}
\label{sec:problem}

\begin{table}[t]
\centering
\caption{Symbols and descriptions.}
\label{tab:symbol}
\small
\begin{tabular}{|p{2.0cm}|p{5.6cm}|}
\hline
\textbf{Notation} & \textbf{Description} \\ \hline
$\mathcal{T},\ n$ & table set and its size, $n=|\mathcal{T}|$\\ \hline
$\mathcal{E}$ & distinct directed foreign-key (FK) table pairs\\ \hline
$\mathcal{Z},\ K$ & cluster partition and its cluster count\\ \hline
$\mathbf{x}_t,\ \mathbf{X}$ & centered, projected table vector and matrix\\ \hline
$\mathbf r_i,\ \mathbf h_i$ & uncentered latent vector and contextual role\\ \hline
$\Psi,\ \Psi_{\mathrm M}$ & model parameters and their fitted values\\ \hline
$S(C;\Psi)$ & variational score of cluster $C$\\ \hline
$J(\mathcal{Z},\Psi)$ & probabilistic objective\\ \hline
$\mathcal{Z}_{\mathrm{M}}$, $K_{\mathrm{M}}$ & default partition and its cluster count\\ \hline
$\mathcal{U}_t,\ m_t$ & frontier at round $t$ and its size\\ \hline
$G\subseteq\mathcal{U}_t$ & candidate combination of frontier nodes\\ \hline
$\mathcal{F}_t,\ \mathcal{A}_t$ & candidate catalog and disjoint selection\\ \hline
$d_t(G)$ & objective change per group removed\\ \hline
$\tau_t$ & adaptive cost threshold at round $t$\\ \hline
$w(G)$, $W(\mathcal{A}_t)$ & individual and total group count reduction\\ \hline
\end{tabular}
\end{table}

Let $\mathcal{D}$ be a relational schema with table set $\mathcal{T}$ and foreign-key constraints.
We represent these constraints as a set $\mathcal{E}$ of distinct directed table pairs: $(t,u)\in\mathcal{E}$ if $t\neq u$ and a foreign key references table $u$ from table $t$.
Table~\ref{tab:symbol} summarizes the notation.

\noindent\textbf{Definition 1 (Functional Cluster Discovery).}
Given a relational schema $\mathcal{D}$, \emph{functional cluster discovery} aims to infer a default partition $\mathcal Z_{\mathrm M}=\{\mathcal C_1,\ldots,\mathcal C_{K_{\mathrm M}}\}$ such that the tables in each cluster jointly serve a functional area.
The clusters are nonempty and satisfy
\begin{equation}
 \bigcup_{i=1}^{K_{\mathrm M}}\mathcal{C}_i=\mathcal{T},
 \qquad \mathcal{C}_i\cap\mathcal{C}_j=\emptyset\quad(i\ne j).
 \label{eq:partition}
\end{equation}

To support multiple granularities, default clusters are grouped by functional compatibility, yielding a collection of partitions $\{\mathcal{V}_{\ell}\}_{\ell=1}^{L}$ in which merged clusters jointly serve broader functions.

\section{Overview of MODA}
\label{sec:moda-overview}

In this paper, we present a novel framework, named \Ours, for functional cluster discovery.
Given a relational schema, \Ours proceeds in two phases: \textit{Probabilistic Table-to-Cluster Formation} infers a default partition, and \textit{Cluster-to-Tree Organization} organizes the resulting clusters into a tree supporting multi-granularity views.

In the \textit{Table-to-Cluster Formation} phase, we learn table representations from schema metadata and LLM-generated descriptions through foreign-key-guided contrastive learning.
However, tables serving a common function play distinct roles that depend on the cluster context, so representation similarity alone cannot capture functional compatibility.
We therefore introduce a probabilistic compatibility model that defines latent contextual roles relative to other cluster members to jointly explain within-cluster semantic variation and outgoing foreign-key references.
Because these roles change with cluster membership, each candidate cluster is scored as a whole by re-inferring its roles.
We combine these cluster scores into a probabilistic objective over complete partitions and minimize it by alternating between local partition updates and model parameter updates to obtain the default partition.

In the \textit{Cluster-to-Tree Organization} phase, we organize the default clusters into a tree supporting multi-granularity views. 
At each round, we measure the cost of merging a subset of clusters by the change in the probabilistic objective per group removed.
Because cluster subsets grow exponentially in number, we evaluate all pairs in the current view to set an adaptive cost threshold and retain compatible pairs.
We then sequentially extend compatible pairs into multiway candidates and evaluate each extended subset as a whole under the same threshold.
Since candidates may share clusters, we use a greedy weighted set packing algorithm to select disjoint candidates, merge each selected candidate into a parent node, and retain unselected clusters to form the next view.
Repeating this process across rounds produces progressively broader views while preserving the default clusters as leaves and intermediate groups in the tree for expansion.

\section{Table-to-Cluster Formation}
\label{sec:single-resolution}

\begin{figure}[t]
\centering
\includegraphics[width=\columnwidth]{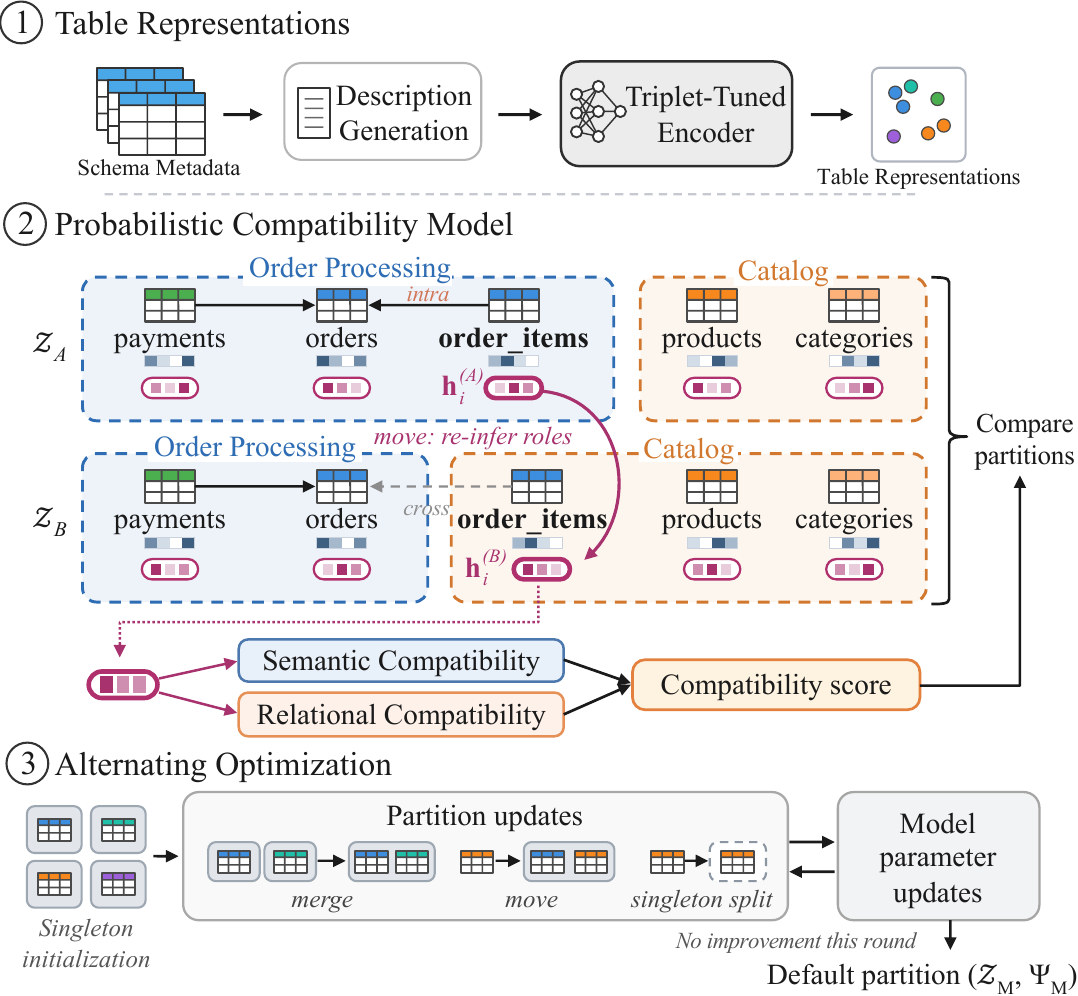}
\caption{Overview of Table-to-Cluster Formation.
}
\label{fig:pipeline-mod}
\end{figure}

In this section, we present the \textit{Table-to-Cluster Formation} phase of \Ours, which infers the default partition $\mathcal{Z}_{\mathrm{M}}$ (Figure~\ref{fig:pipeline-mod}).
First, we learn table representations from LLM-generated descriptions and foreign-key relationships (Section~\ref{sec:representation}).
However, table representations alone cannot capture diverse roles that change dynamically with the candidate cluster context.
We therefore introduce a probabilistic compatibility model that couples contextual roles within each cluster with model parameters to explain table representations and foreign-key references (Section~\ref{sec:modules}).
Next, we derive cluster scores from this model and combine them into a probabilistic objective for comparing candidate partitions (Section~\ref{sec:probabilistic-objective}).
Since the partition defines the cluster contexts while the model parameters determine the cluster scores, we alternate between partition updates and parameter estimation, where scoring any candidate cluster re-infers its contextual roles (Section~\ref{sec:inference}).

\subsection{Table Representations}
\label{sec:representation}

\noindent\textbf{Motivation.}
Functional clustering requires understanding what tables represent and how they are used together. 
Schema metadata provides clues through names, attributes, and foreign-key references, but often leaves table semantics and joint usage implicit.
Building on Schuyler~\citep{laskowski2025schuyler}, we make these semantics explicit by generating table descriptions from schema metadata, encoding them with a pretrained language model, and fine-tuning the encoder via triplet loss.
To construct training triplets, Schuyler identifies entity, entity-detail, and cross-reference tables and pairs only tables directly connected by foreign keys.
However, this pairing rule excludes pairs linked indirectly through common referencing tables.
We therefore introduce co-citation patterns alongside subordinate foreign-key patterns to capture both direct and indirect structural cues during contrastive fine-tuning.

\noindent\textbf{LLM-Based Table Description Generation.}
For each table $t \in \mathcal{T}$, an LLM generates a description from its name, column names and data types, primary key, and foreign keys, whereas Schuyler additionally uses sampled records.
The prompt, given in Appendix~A of the online full version~\cite{liu2026modafull}, guides the LLM to explain what a row represents, group main fields by purpose, and summarize foreign-key relationships.

We concatenate the description with the table name and ordered column names to form the textual input $y_t$.
We then encode $y_t$ with the pretrained Sentence Transformer all-mpnet-base-v2~\citep{sentencetransformersallmpnetv2} as $\mathrm{f}_\phi$ and $\ell_2$-normalize its output:
\begin{equation}
 \mathbf{e}_t = \frac{\mathrm{f}_\phi(y_t)}{\|\mathrm{f}_\phi(y_t)\|_2} \in \mathbb{R}^{d_0}.
 \label{eq:representation}
\end{equation}

\noindent\textbf{Foreign-Key-Guided Contrastive Learning.}
To incorporate structural relationships into table representations, we construct positive pairs from two complementary foreign-key patterns:

\begin{itemize}[leftmargin=10pt, topsep=1pt]
\item \textit{\textbf{Subordinate pairs.}}
A table whose foreign keys all reference a single target typically provides supplementary details about that target.
To avoid connecting tables across functional areas via widely referenced hub tables, we include the pair only when the target's in-degree is below a threshold $\theta$.

\item \textit{\textbf{Co-citation pairs.}}
Tables referenced by the same set of tables often jointly support a common function.
Two tables therefore form a positive pair when they are referenced by the exact same nonempty set of tables.
\end{itemize}

Treating each positive pair in both directions as $(a, p)$, we sample a negative table $s$ uniformly from $\mathcal{T}\setminus\{a, p\}$ to form $\mathcal{R}_{\mathrm{tri}}$ and update $\phi$ by minimizing the triplet loss~\citep{reimers2019sentencebert}:
\begin{equation}
 \mathcal L_{\mathrm{tri}}(\phi)=
 \frac{1}{|\mathcal R_{\mathrm{tri}}|}
 \sum_{(a,p,s)\in\mathcal R_{\mathrm{tri}}}
 \left[
 \|\mathbf e_a-\mathbf e_p\|_2
 -\|\mathbf e_a-\mathbf e_s\|_2+\gamma
 \right]_+,
 \label{eq:triplet-loss}
\end{equation}
where \([u]_+=\max(u,0)\) and \(\gamma\) is the triplet margin.

After mean-centering and projection onto the leading $d$ principal components, the embeddings form $\mathbf{X}\in\mathbb{R}^{n\times d}$, whose rows $\mathbf{x}_t$ serve as semantic observations for the compatibility model.

\subsection{A Probabilistic Compatibility Model}
\label{sec:modules}

\noindent\textbf{Motivation.}
Tables within a functional cluster often differ semantically because they play distinct roles in supporting a common function.
Semantic similarity alone is therefore insufficient for assessing functional compatibility.
Moreover, because a table's role depends on the other cluster members, the same table may take on different roles across candidate clusters.
To capture this context dependence, we introduce a probabilistic compatibility model that evaluates whether tables jointly serve a common function.
For example, although \tablehl{tablegreen}{payments} and \tablehl{tablepurple}{shipments} differ semantically from \tablehl{tableblue}{orders}, their respective roles within an order-processing cluster account for these differences.

\noindent\textbf{Model Overview.}
Our probabilistic compatibility model is a latent-variable model that couples a semantic compatibility component for table representations $\mathbf{X}$ with a relational compatibility component for foreign-key references $\mathcal{E}$ under a candidate partition $\mathcal{Z}$.
Specifically, the semantic compatibility component models each table representation with a Gaussian distribution whose mean combines a cluster center and a role-dependent offset.
Meanwhile, the relational compatibility component assigns probabilities to foreign-key targets and uses the same latent contextual roles to adjust each source table's propensity to reference other cluster members.
Consequently, the two components share the same contextual roles and jointly inform role inference within each cluster.
Both components use model parameters to map contextual roles to semantic offsets and within-cluster reference propensities, respectively.
Moreover, because these parameters apply across clusters, they can be estimated from observations over the entire schema even when individual clusters contain few tables.
Together, the two components define a joint likelihood that forms the basis of the probabilistic objective in Section~\ref{sec:probabilistic-objective} for comparing candidate partitions.

\noindent\textbf{Contextual Roles.}
Let $\mathcal{Z}$ be a partition of the table set $\mathcal{T}$, and let $C \in \mathcal{Z}$ denote a candidate cluster of $n_C = |C|$ tables.
To express each table's role relative to the other cluster members, we center its latent vector within $C$.
For each table $i \in \mathcal{T}$, we introduce an uncentered latent vector $\mathbf{r}_i \in \mathbb{R}^q$ with prior $\mathcal{N}(\mathbf{0}, \mathbf{I}_q)$ and define the latent contextual role of $i \in C$ as
\begin{equation}
\mathbf{h}_i = \mathbf{r}_i - \bar{\mathbf{r}}_C, \qquad \bar{\mathbf{r}}_C = \frac{1}{n_C}\sum_{j \in C} \mathbf{r}_j.
\label{eq:contextual-role}
\end{equation}
By construction, $\sum_{i \in C}\mathbf{h}_i = \mathbf{0}$, so a singleton cluster ($n_C = 1$) has $\mathbf{h}_i = \mathbf{0}$.
Rather than assigning tables to predefined business categories, our model infers continuous roles $\mathbf{h}_i$ from the representations $\{\mathbf{x}_j\}_{j \in C}$ and outgoing foreign-key references of $C$.
Because both centering and joint role inference depend on the members of $C$, a table's contextual role adapts dynamically whenever cluster membership changes.

\noindent$\bullet$~\textbf{Semantic Compatibility.}
Given the contextual roles, we model each table representation $\mathbf{x}_i \in \mathbb{R}^d$ through a cluster center $\boldsymbol{\mu}_C$ that captures shared semantics and a role-dependent offset that accounts for intra-cluster variation.
We map $\mathbf{h}_i$ into the representation space via $\mathbf{U}\operatorname{diag}(\boldsymbol{\omega})\mathbf{h}_i$, where $\mathbf{U}\in\mathbb{R}^{d\times q}$ has orthonormal columns ($\mathbf{U}^{\top}\mathbf{U}=\mathbf{I}_q$) and $\boldsymbol{\omega}\in\mathbb{R}_{\geq 0}^{q}$ gives the amplitudes along the $q$ role directions.
Conditional on $\mathcal{Z}$, the cluster centers, the latent roles, and the schema-wide parameters $(\mathbf{U}, \boldsymbol{\omega}, \sigma^2)$ with residual variance $\sigma^2$, table representations follow
\begin{equation}
\mathbf{x}_i \sim \mathcal{N}\!\left(\boldsymbol{\mu}_C + \sigma\mathbf{U}\operatorname{diag}(\boldsymbol{\omega})\mathbf{h}_i,\, \sigma^2\mathbf{I}_d\right), \qquad i \in C.
\label{eq:semantic-observation}
\end{equation}
Because $\sum_{i\in C}\mathbf{h}_i=\mathbf{0}$, the conditional means average to $\boldsymbol{\mu}_C$ over $C$.

To regularize the role offsets and cluster centers, we place a uniform prior on $\mathbf{U}$ over orthonormal frames and specify
\begin{equation}
\begin{aligned}
\sigma^2 &\sim \operatorname{InvGamma}(a_0, b_0), \\
\boldsymbol{\mu}_C \mid \sigma^2 &\sim \mathcal{N}\!\left(\mathbf{0},\, \sigma^2\mathbf{I}_d / \kappa_0\right), \\
\omega_k &\sim \operatorname{HalfNormal}(1), \qquad k = 1, \ldots, q,
\end{aligned}
\label{eq:semantic-priors}
\end{equation}
Here $(a_0, b_0)$ parameterize the inverse-gamma prior, and $\kappa_0 > 0$ controls shrinkage of $\boldsymbol{\mu}_C$ toward the origin of the centered representation space.
Thus, tables within one cluster are explained around a single center via role offsets, whereas separate clusters use independent centers.

\noindent$\bullet$~\textbf{Relational Compatibility.}
Directed foreign-key references provide relational evidence for functional compatibility.
Conditioning on each source table's outgoing reference count, we model its target-selection probabilities through background weights and role-dependent within-cluster adjustments.
Specifically, the background weights reflect incoming reference counts to account for hub tables widely referenced across functional areas.
Let $A_{ij} = \mathbf{1}[(i,j) \in \mathcal{E}]$ and $d_i = \sum_j A_{ij}$. Define
\[
b_j = 1 + \sum_i A_{ij}, \qquad B_i = \sum_{j \ne i} b_j,
\]
giving background target probabilities $p_0(j\mid i)=b_j/B_i$ for $j\ne i$.

Relative to this background, we adjust within-cluster target weights via each source table's reference propensity in $C \in \mathcal{Z}$:
\begin{equation}
\eta_i = \beta + (\boldsymbol{\omega} \odot \mathbf{u})^\top \mathbf{h}_i, \qquad i \in C,
\label{eq:relational-propensity}
\end{equation}
where $\beta \in \mathbb{R}$ is an intercept for baseline within-cluster propensity, $\mathbf{u} \in \mathbb{R}^q$ weights the $q$ role directions, and $\odot$ denotes the elementwise product.
Reusing $\boldsymbol{\omega}$ from~\eqref{eq:semantic-observation} couples active role directions across semantics and foreign keys.
We place independent priors $\beta\sim\mathcal{N}(0,1)$ and $u\sim\mathcal{N}(0,I_q)$ on the schema-wide $\beta$ and $u$.

Let $z_i$ denote the cluster index of table $i$ under $\mathcal{Z}$.
Given $\mathcal{Z}$, the latent roles, and the model parameters, source $i$ selects target $j \ne i$ with probability
\begin{equation}
p(j \mid i) =
\frac{b_j \exp\!\left(\eta_i \mathbf{1}[z_j = z_i]\right)}
{\sum_{\ell \ne i} b_\ell \exp\!\left(\eta_i \mathbf{1}[z_\ell = z_i]\right)}.
\label{eq:relational-target-probability}
\end{equation}
Accordingly, $\exp(\eta_i)$ scales within-cluster target weights relative to $p_0(j \mid i)$ (recovering $p_0$ at $\eta_i = 0$), while cross-cluster references remain permissible under their background weights.
Given the outgoing counts $\{d_i\}$, each source table's foreign-key targets are modeled as independent draws from $p(j\mid i)$.

\subsection{Probabilistic Objective}
\label{sec:probabilistic-objective}

\noindent\textbf{Motivation.}
Given the table representations $\mathbf{X}$ and foreign-key references $\mathcal{E}$, we use the model in Section~\ref{sec:modules} with parameters $\Psi$ to construct a cluster score $S(C;\Psi)$ and a partition objective $J(\mathcal{Z},\Psi)$ for comparing candidate partitions.
Specifically, each cluster is scored as a whole by jointly inferring contextual roles from its representations and references under the proposed membership.

We construct the cluster score in two steps.
First, we define the \emph{cluster marginal likelihood} by integrating over the unknown cluster center and contextual roles under their priors, accounting for their uncertainty.
Second, since the role integral generally has no closed form, we use \emph{variational approximation} to derive a computable lower bound on this log marginal likelihood.
Maximizing this bound yields both an approximate role posterior and the cluster score $S(C;\Psi)$.

The model parameters $\Psi=(\mathbf{U},\boldsymbol{\omega},\mathbf{u},\beta,\sigma^2)$ apply across clusters and are estimated jointly with $\mathcal{Z}$.
Given $\Psi$, each cluster can be scored separately.
Accordingly, under a uniform prior over partitions, we combine these scores with the parameter priors and compare candidate partitions by minimizing
\begin{equation}
J(\mathcal{Z}, \Psi) = -\sum_{C \in \mathcal{Z}} S(C; \Psi) - \log p(\Psi),
\label{eq:joint-objective}
\end{equation}
where $S(C; \Psi)$ is the variational cluster score constructed below and $\log p(\Psi)$ collects the parameter log priors from Section~\ref{sec:modules}.

\noindent\textbf{Cluster Marginal Likelihood.}
The evidence for a cluster $C$ evaluates how well a common center and a single set of contextual roles jointly explain its table representations $\mathbf{X}_C = (\mathbf{x}_i)_{i \in C}$ and outgoing references $\mathcal{E}_C = \{(i, j) \in \mathcal{E} : i \in C\}$.
For each source table $i \in C$, define
\begin{equation}
a_{iC} = \sum_{\substack{j \in C \\ j \ne i}} b_j, \qquad
a_{i0} = \sum_{j \notin C} b_j, \qquad
e_{iC} = \sum_{j \in C} A_{ij}.
\label{eq:cluster-target-statistics}
\end{equation}
Here $a_{iC}$ and $a_{i0}$ are the total background weights of eligible targets within and outside $C$ ($a_{iC} + a_{i0} = B_i$), and $e_{iC}$ counts the observed references from $i$ to tables in $C$.
By~\eqref{eq:relational-target-probability}, the conditional log likelihood ratio of $\mathcal{E}_C$ relative to the background likelihood $p_0(\mathcal{E}_C)= \prod_{(i,j)\in\mathcal{E}_C}p_0(j\mid i)$ depends on $\mathcal{Z}$ only through $C$:
\begin{equation}
g_C(\mathbf{r}_C; \Psi) = \sum_{i \in C} \left[
e_{iC}\eta_i - d_i \log \frac{a_{iC} e^{\eta_i} + a_{i0}}{B_i}
\right],
\label{eq:cluster-relational-ratio}
\end{equation}
where $\mathbf{r}_C=(\mathbf{r}_i)_{i\in C}$ and $\eta_i$ depends on $\mathbf{r}_C$ through the contextual role $\mathbf{h}_i$ in~\eqref{eq:relational-propensity}.
Under the Gaussian prior in~\eqref{eq:semantic-priors}, $\boldsymbol{\mu}_C$ integrates out analytically~\citep{murphy2007conjugate}, yielding the marginal semantic density $p(\mathbf{X}_C \mid \mathbf{r}_C, \Psi)$.
With $p(\mathbf{r}_C) = \prod_{i \in C} \mathcal{N}(\mathbf{r}_i \mid \mathbf{0}, \mathbf{I}_q)$, the joint log evidence of $C$ relative to the background is
\begin{equation}
\begin{aligned}
&\log \frac{p(\mathbf{X}_C, \mathcal{E}_C \mid \mathcal{Z}, \Psi)}{p_0(\mathcal{E}_C)} \\
&\quad = \log \int p(\mathbf{X}_C \mid \mathbf{r}_C, \Psi)\, e^{g_C(\mathbf{r}_C; \Psi)} p(\mathbf{r}_C) \,\mathrm{d}\mathbf{r}_C.
\end{aligned}
\label{eq:cluster-evidence}
\end{equation}
However, the relational log normalizer leaves no general closed form for the integral over $\mathbf{r}_C$.

\noindent\textbf{Variational Approximation.}
Let $\mathcal{Q}_C$ be the family of full-covariance Gaussian distributions over $\mathbf{r}_C$.
For any $Q_C \in \mathcal{Q}_C$, the semantic expectation and Kullback--Leibler (KL) divergence are analytic, and each $\eta_i$ is Gaussian with mean $\bar{\eta}_i = \mathbb{E}_{Q_C}[\eta_i]$ and variance $v_i = \operatorname{Var}_{Q_C}(\eta_i)$.
For $1<n_C<n$, bounding the second derivative of the log normalizer in~\eqref{eq:cluster-relational-ratio} by $1/4$ yields a tractable lower bound $\widetilde{g}_C(Q_C;\Psi) \leq \mathbb{E}_{Q_C}[g_C(\mathbf{r}_C;\Psi)]$:
\begin{equation}
\widetilde{g}_C(Q_C; \Psi) = \sum_{i \in C} \left[
e_{iC}\bar{\eta}_i - d_i \log \frac{a_{iC} e^{\bar{\eta}_i} + a_{i0}}{B_i} - \frac{d_i v_i}{8}
\right].
\label{eq:relational-expectation-bound}
\end{equation}
We then define the cluster score by maximizing the resulting bound:
\begin{equation}
\begin{aligned}
S(C; \Psi) = \max_{Q_C \in \mathcal{Q}_C} \Big\{ &
\mathbb{E}_{Q_C}\!\big[\log p(\mathbf{X}_C \mid \mathbf{r}_C, \Psi)\big] \\
& + \widetilde{g}_C(Q_C; \Psi) - \operatorname{KL}\!\big(Q_C \,\|\, p(\mathbf{r}_C)\big) \Big\},
\end{aligned}
\label{eq:variational-cluster-score}
\end{equation}
which lower-bounds~\eqref{eq:cluster-evidence}.
Solving~\eqref{eq:variational-cluster-score} performs role inference: the maximizer $Q_C^*$ approximates the posterior over roles in $C$, while the optimum supplies its score.
The first two terms favor roles that jointly explain the representations and references of $C$, whereas the KL term penalizes departures from the prior.
See Appendix~B of the online full version~\cite{liu2026modafull} for derivations and optimization.

Merging two clusters replaces their separate centers with a single center and alters which foreign-key targets fall within the merged group.
Consequently, the objective jointly weighs these semantic and relational changes when comparing the merged cluster against keeping the two separate.

\subsection{Alternating Optimization}
\label{sec:inference}

\noindent\textbf{Motivation.}
To obtain the default partition $\mathcal{Z}_{\mathrm{M}}$ and fitted parameters $\Psi_{\mathrm{M}}$, we minimize $J(\mathcal{Z}, \Psi)$ in~\eqref{eq:joint-objective} over the discrete partition $\mathcal{Z}$ and continuous parameters $\Psi$.
However, estimating $\Psi$ depends on the cluster contexts defined by $\mathcal{Z}$, whereas updating $\mathcal{Z}$ requires $\Psi$ to score candidate clusters.
We therefore alternate between \emph{partition updates} and \emph{parameter updates}.
Specifically, \emph{partition updates} search for cluster merges and table reassignments that decrease $J$ under the current $\Psi$, whereas \emph{parameter updates} re-estimate $\Psi$ given the resulting partition.
In both steps, evaluating any cluster invokes role inference via~\eqref{eq:variational-cluster-score}.

\noindent$\bullet$~\textbf{Partition Updates.}
Search starts with one table per cluster.
To restrict the search space, we construct a candidate neighborhood $\mathcal{N}(C)$ for each cluster $C \in \mathcal{Z}$.
It contains clusters linked to $C$ by a foreign key in either direction and up to five clusters in $\mathcal{Z} \setminus \{C\}$ whose mean representations have the highest cosine similarity to that of $C$.
Because $J$ is additive across clusters for a given $\Psi$, evaluating a candidate update only rescores the affected clusters while reusing cached scores for all others.
We accept $\mathcal{Z}'$ only if $J(\mathcal{Z}',\Psi)<J(\mathcal{Z},\Psi)-\varepsilon$ for an improvement tolerance $\varepsilon>0$.

Each round first merges clusters and then reassigns individual tables to revise earlier merge decisions.
For merges, a pair $\{C, C'\}$ is eligible if $C' \in \mathcal{N}(C)$ or $C \in \mathcal{N}(C')$.
We repeatedly apply the eligible merge with the largest decrease in $J$ until none satisfies the acceptance criterion.
During reassignment, tables are visited sequentially.
For each table $i \in C$, we consider moving it to a cluster in $\mathcal{N}(C)$ or, when $|C| > 1$, splitting it into a new singleton cluster, and apply the candidate with the largest decrease in $J$ if it satisfies the same criterion.
Reassignment sweeps stop when a full pass accepts no move or reaches the sweep limit.

\noindent$\bullet$~\textbf{Parameter Updates.}
At the end of each partition round, we re-estimate $\Psi$ across all clusters by minimizing $J(\mathcal{Z}, \Psi)$ under the parameter constraints.
By contrast with local partition moves, $\Psi$ affects every cluster, so each candidate parameter evaluation recomputes all cluster scores in $\mathcal{Z}$.
An updated $\Psi$ is accepted only if it decreases $J$ by more than $\varepsilon$.

\noindent\textbf{Termination and Output.}
When a round accepts neither a partition update nor a parameter update, we retry parameter estimation from alternative initializations.
If an improving $\Psi$ is found, search resumes; otherwise, it terminates.
At termination, no candidate merge, table move, or singleton split in the neighborhood decreases $J$ by more than $\varepsilon$ under $\Psi_{\mathrm{M}}$.

Algorithm~\ref{alg:copclust} summarizes \textit{Table-to-Cluster Formation}.
Given a schema $\mathcal{D}$, it computes table representations and background weights, and initializes a singleton partition and the model parameters (lines~1--3).
Each round then performs cluster merges (lines~6--9), table moves (lines~10--14), and parameter updates (lines~15 and~19).
If a round accepts no update, parameter estimation is retried from alternative initializations before terminating (lines~16--18).
Finally, the algorithm returns the default partition $\mathcal{Z}_{\mathrm{M}}$ ($K_{\mathrm{M}} = |\mathcal{Z}_{\mathrm{M}}|$) and fitted parameters $\Psi_{\mathrm{M}}$ for \textit{Cluster-to-Tree Organization} (line~20).

\begin{algorithm}[t]
\footnotesize
\DontPrintSemicolon
\SetAlgoNlRelativeSize{-1}
\SetInd{0.4em}{0.8em}
\SetKwInput{KwIn}{Input}
\SetKwInput{KwOut}{Output}
\SetKw{Break}{break}
\caption{Table-to-Cluster Formation}
\label{alg:copclust}
\KwIn{Schema $\mathcal D$; prior hyperparameters; tolerance $\varepsilon>0$.}
\KwOut{Default partition $\mathcal Z_{\mathrm M}$; model parameters $\Psi_{\mathrm M}$.}
$\mathbf X\leftarrow\mathrm{TableRepresentations}(\mathcal D)$; $\mathcal E\leftarrow\mathrm{DirectedFKPairs}(\mathcal D)$\;
$b_j\leftarrow 1+|\{i:(i,j)\in\mathcal E\}|$ $(j\in\mathcal T)$\;
$\mathcal Z\leftarrow\mathrm{Singletons}(\mathcal T)$; $\Psi\leftarrow\mathrm{InitParameters}(\mathbf X)$\;
\While{\textnormal{true}}{
  $j_{\mathrm{cur}}\leftarrow J(\mathcal Z,\Psi)$; $j_0\leftarrow j_{\mathrm{cur}}$\;
  \tcp{Cluster merges}
  \While{$|\mathcal Z|>1$}{
    $(\mathcal Z^\star,j^\star)\leftarrow\mathrm{BestMerge}(\mathcal Z,\Psi)$\;
    \lIf{$j^\star\ge j_{\mathrm{cur}}-\varepsilon$}{\Break}
    $(\mathcal Z,j_{\mathrm{cur}})\leftarrow(\mathcal Z^\star,j^\star)$\;
  }
  \tcp{Table moves}
  \Repeat{\textnormal{no move is accepted or sweep limit is reached}}{
    \ForEach{$i\in\mathcal T$}{
      $(\mathcal Z^\star,j^\star)\leftarrow\mathrm{BestMove}(\mathcal Z,i,\Psi)$\;
      \lIf{$j^\star<j_{\mathrm{cur}}-\varepsilon$}{$(\mathcal Z,j_{\mathrm{cur}})\leftarrow(\mathcal Z^\star,j^\star)$}
    }
  }
  \tcp{Parameter updates}
  $\Psi^\star\leftarrow\mathrm{FitParameters}(\mathcal Z,\Psi)$; $j^\star\leftarrow J(\mathcal Z,\Psi^\star)$\;
  \If{$j_{\mathrm{cur}}=j_0$ \textnormal{and} $j^\star\ge j_{\mathrm{cur}}-\varepsilon$}{
    $\Psi^\star\leftarrow\mathrm{FitWithRestarts}(\mathcal Z,\Psi)$; $j^\star\leftarrow J(\mathcal Z,\Psi^\star)$\;
    \lIf{$j^\star\ge j_{\mathrm{cur}}-\varepsilon$}{\Break}
  }
  \lIf{$j^\star<j_{\mathrm{cur}}-\varepsilon$}{$(\Psi,j_{\mathrm{cur}})\leftarrow(\Psi^\star,j^\star)$}
}
\Return{$\mathcal Z,\Psi$}\;
\end{algorithm}

\noindent\textbf{Complexity.}
Under a partition with $K$ clusters and maximum foreign-key cluster degree $\delta$, each merge scan evaluates at most $\min\{\binom{K}{2}, K(\delta + 5)\}$ unordered pairs, and examining a table evaluates at most $\delta + 6$ move or split candidates.
Each partition candidate solves~\eqref{eq:variational-cluster-score} for at most two modified clusters (whose cost depends on cluster size, $d$, and $q$), whereas each objective evaluation during parameter updates rescores all $K$ clusters.

\section{Cluster-to-Tree Organization}
\label{sec:moplus}

In this section, we present the \textit{Cluster-to-Tree Organization} phase of \Ours, which organizes the default partition $\mathcal{Z}_{\mathrm{M}}$ into a tree supporting multi-granularity views.
Because \textit{Table-to-Cluster Formation} captures functional areas at only one granularity, understanding the schema at different levels of detail calls for grouping clusters whose tables jointly serve broader functions.
We therefore evaluate the functional compatibility of candidate cluster combinations under the same probabilistic objective.
However, compatible candidates may share clusters and cannot coexist in the same view, so finding an optimal disjoint selection forms an NP-hard weighted set packing (WSP) problem (Section~\ref{sec:m2-frontiers}).
Moreover, since possible candidates grow exponentially in number, we derive an adaptive threshold from pairwise costs and selectively extend compatible pairs into multiway candidates (Section~\ref{sec:m2-candidates}).
Finally, we apply a greedy WSP algorithm across rounds to form progressively broader views while preserving finer groups in the tree for expansion (Section~\ref{sec:m2-construction}).

\subsection{Objective and Hardness Analysis}
\label{sec:m2-frontiers}

To form broader views across rounds, we iteratively merge compatible clusters while retaining finer groups in an output tree $\mathcal{H}$ for expansion.
Specifically, we call each default cluster in $\mathcal{Z}_{\mathrm{M}}$ a \emph{base cluster}.
The base clusters form the leaves of $\mathcal{H}$, and each internal node represents the union of its children.
At round $t$, let $\mathcal{U}_t$ denote the \emph{frontier}, namely the set of $m_t = |\mathcal{U}_t|$ tree nodes in the current view.
Their table sets form a partition $\mathcal{Z}_t$; initially, the frontier contains the base clusters with partition $\mathcal{Z}_{\mathrm{M}}$.

Functional compatibility among clusters concerns whether their tables can jointly support a broader function when merged.
Using the fitted parameters $\Psi_{\mathrm{M}}$, we write $J(\mathcal{Z}) = J(\mathcal{Z}, \Psi_{\mathrm{M}})$ to evaluate candidate merges.
For a candidate combination $G \subseteq \mathcal{U}_t$ containing at least two nodes, let $\mathcal{Z}_t[G]$ replace the clusters in $G$ with their union and keep all other clusters unchanged.
Thus, the objective change $J(\mathcal{Z}_t[G])-J(\mathcal{Z}_t)$ measures the cost of merging $G$, so smaller changes are preferred. 
Since $J(\mathcal{Z})$ is additive over clusters under $\Psi_{\mathrm{M}}$, this change depends only on the clusters in $G$ and their union; scoring the union re-infers the contextual roles of its tables.

Moreover, candidates of different sizes reduce the group count by different amounts.
Merging $|G|$ frontier nodes reduces the number of groups in the view by $w(G) = |G| - 1$.
Because merging more groups may incur a larger total change in $J$ while requiring a smaller change per group removed, we normalize the objective change by $w(G)$ to define the combination cost:
\begin{equation}
 d_t(G)=\frac{J(\mathcal{Z}_t[G])-J(\mathcal{Z}_t)}{w(G)}.
 \label{eq:m2-combination-cost}
\end{equation}

Given a cost threshold $\tau_t$, let $\mathcal{F}_t$ be a finite catalog of candidates satisfying $d_t(G) \leq \tau_t$ (constructed in Section~\ref{sec:m2-candidates}).
Candidates in $\mathcal{F}_t$ may share frontier nodes; however, selecting overlapping candidates would place the same tables in multiple groups and violate the partition requirement.
Selected candidates must therefore be disjoint.
For a disjoint selection $\mathcal{A}_t \subseteq \mathcal{F}_t$, the individual reductions are additive, so the next view contains $m_t - \sum_{G \in \mathcal{A}_t} w(G)$ groups.
Consequently, minimizing this group count in round $t$ is equivalent to solving
\begin{equation}
\begin{aligned}
\max_{\mathcal{A}_t\subseteq\mathcal{F}_t}\quad
&W(\mathcal A_t)=\sum_{G\in\mathcal A_t}w(G),\\
\text{subject to}\quad
&G\cap G'=\varnothing
\quad(G\ne G',\;G,G'\in\mathcal{A}_t).
\end{aligned}
\label{eq:m2-round-packing}
\end{equation}
Here the objective maximizes the total group count reduction, while the disjointness constraint ensures that each frontier node participates in at most one selected candidate.
This yields a weighted set packing (WSP) problem~\cite{chandra2001greedy} over the candidate catalog $\mathcal{F}_t$.

\begin{modatheorem}[NP-hardness of Candidate Selection]
\label{thm:m2-packing-hard}
Given an explicitly listed candidate catalog $\mathcal F_t$, maximizing \eqref{eq:m2-round-packing} is NP-hard, even when each candidate contains exactly three frontier nodes.
\end{modatheorem}

The proof is provided in Appendix~C of the online full version~\cite{liu2026modafull}.
This hardness result motivates a greedy algorithm for selecting disjoint candidates.

\subsection{Adaptive Candidate Generation}
\label{sec:m2-candidates}

\noindent\textbf{Motivation.}
Constructing the catalog $\mathcal F_t$ requires finding subsets of two or more frontier nodes whose costs stay within $\tau_t$.
However, the number of node subsets grows exponentially with the frontier size $m_t$, so exhaustive evaluation is infeasible.
By contrast, the number of node pairs grows quadratically with $m_t$; we can therefore evaluate all pairs directly to set the adaptive threshold $\tau_t$ and identify compatible pairs.
Subsequently, these pair costs guide the sequential extension of compatible pairs into multiway candidates, where each extended subset is evaluated as a whole.

\noindent\textbf{Pairwise Candidates.}
For each unordered pair $G=\{u,v\}\subseteq\mathcal{U}_t$, evaluating $J(\mathcal{Z}_t[G])$ determines its cost $d_t(G)$ under~\eqref{eq:m2-combination-cost}.
Let $D_t$ collect the costs $d_t(G)$ of all unordered pairs on $\mathcal U_t$.
Because both the frontier size $m_t$ and the scale of pair costs change across rounds, we recompute the cost threshold at each round from $D_t$:
\begin{equation}
 \alpha_t=m_t^{-1/2},\qquad
 \tau_t=\operatorname{Quantile}_{\alpha_t}(D_t).
 \label{eq:m2-threshold}
\end{equation}
Accordingly, pairs satisfying $d_t(G)\leq\tau_t$ are retained as compatible pairs in $\mathcal F_t$.
When $m_t$ is larger, $\alpha_t$ is smaller and selects a lower quantile of $D_t$; consequently, each node has approximately $\alpha_t(m_t-1)$ compatible partners on average, which scales as $\sqrt{m_t}$.

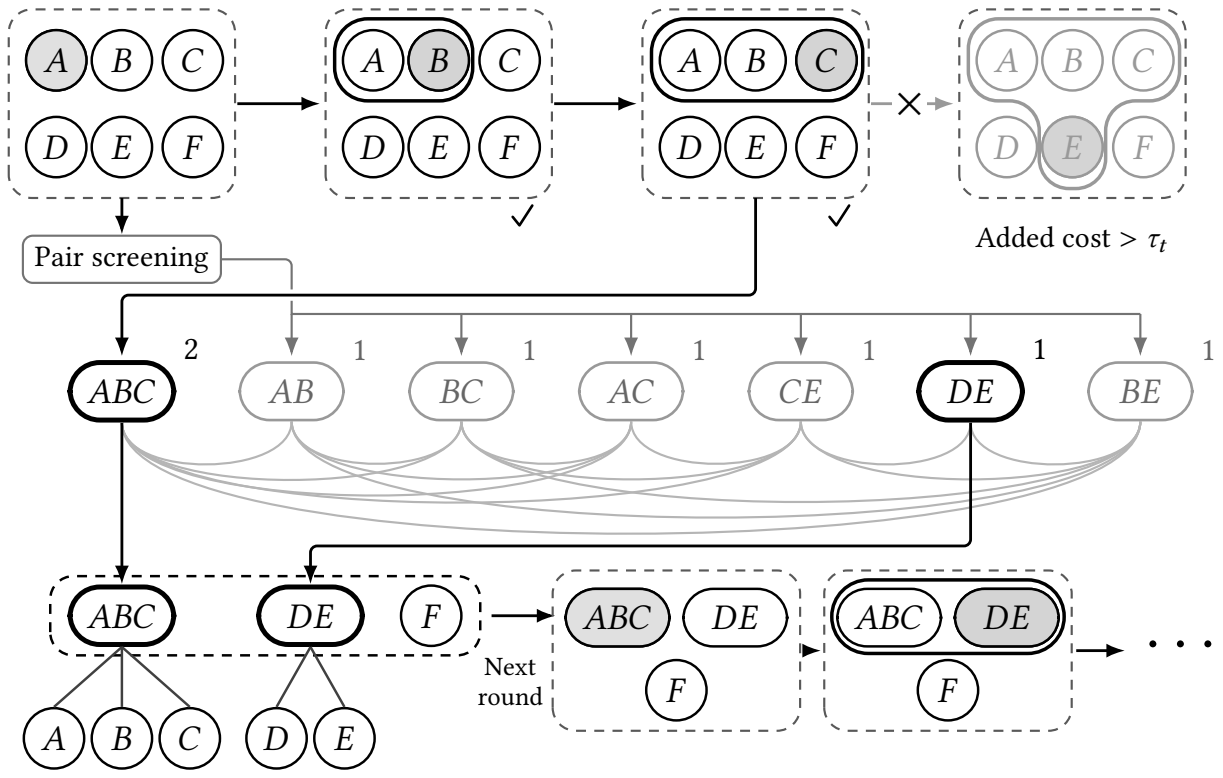
\begin{figure}[t]
\centering
\resizebox{\columnwidth}{!}{\begingroup
\usetikzlibrary{arrows.meta,calc}
\tikzset{
  leaf/.style={circle,draw=black,line width=.75pt,minimum size=6.4mm,
    inner sep=0pt,font=\fontsize{11}{12}\selectfont},
  frame/.style={draw=black!65,dash pattern=on 3pt off 2.5pt,
    rounded corners=7pt,line width=.65pt},
  flow/.style={-{Latex[length=2mm,width=1.5mm]},line width=.85pt},
  candidate/.style={draw=black!40,text=black!60,fill=white,
    rounded corners=9pt,line width=.8pt,minimum height=6.1mm,
    minimum width=11mm,inner xsep=3pt,font=\fontsize{11}{12}\selectfont},
  selected/.style={candidate,draw=black,text=black,line width=1.5pt},
  note/.style={font=\fontsize{9}{10}\selectfont},
  conflict/.style={draw=black!29,line width=.65pt},
  treeedge/.style={draw=black!75,line width=.75pt}
}
\begin{tikzpicture}[x=.8cm,y=1cm,font=\fontsize{10}{11}\selectfont]

  \foreach \xx/\stage in {1.6/0,5.8/1,10.0/2,14.2/3}{
    \begin{scope}[shift={(\xx,6.83)}]
      \draw[frame] (-1.50,-1.00) rectangle (1.50,1.00);
      \foreach \name/\nx/\ny in {A/-.87/.46,B/0/.46,C/.94/.46,D/-.87/-.46,E/0/-.46,F/.94/-.46}{
        \ifnum\stage=3
          \node[leaf,draw=black!40,text=black!40] (v\stage\name) at (\nx,\ny) {$\name$};
        \else
          \node[leaf] (v\stage\name) at (\nx,\ny) {$\name$};
        \fi
      }
      \ifnum\stage=0
        \node[leaf,fill=black!12] at (-.87,.46) {$A$};
      \fi
      \ifnum\stage=1
        \node[leaf,fill=black!17] at (0,.46) {$B$};
        \draw[line width=1.05pt,rounded corners=10pt]
          (-1.38,.03) rectangle (.45,.90);
        \draw[line width=.8pt,line cap=round,line join=round] (.98,-1.20)--(1.07,-1.29)--(1.24,-1.08);
      \fi
      \ifnum\stage=2
        \node[leaf,fill=black!17] at (.94,.46) {$C$};
        \draw[line width=1.05pt,rounded corners=10pt]
          (-1.38,.03) rectangle (1.42,.90);
        \draw[line width=.8pt,line cap=round,line join=round] (.98,-1.20)--(1.07,-1.29)--(1.24,-1.08);
      \fi
      \ifnum\stage=3
        \node[leaf,draw=black!40,text=black!40,fill=black!17] at (0,-.46) {$E$};
        \draw[draw=black!40,line width=1.05pt,rounded corners=9pt]
          (-1.38,.90)--(1.42,.90)--(1.42,.03)--(.44,.03)
          --(.44,-.90)--(-.44,-.90)--(-.44,.03)--(-1.38,.03)--cycle;
      \fi
    \end{scope}
  }

  \draw[flow] (3.13,6.83)--(4.23,6.83);
  \draw[flow] (7.33,6.83)--(8.43,6.83);
  \draw[flow,draw=black!40] (11.53,6.83)--(12.63,6.83);
  \node[fill=white,inner sep=1pt,font=\fontsize{13}{14}\selectfont]
    at (12.04,6.83) {$\times$};
  \node[note] at (14.2,5.39) {Added cost $>\tau_t$};

  \node[note,draw=black!55,line width=.65pt,rounded corners=3pt,
    fill=white,minimum height=5mm,minimum width=2.1cm]
    (pairscreen) at (1.60,5.18) {Pair screening};
  \draw[flow] (1.60,5.83)--(pairscreen.north);
  \draw[black!55,line width=.65pt,rounded corners=2pt]
    (pairscreen.east)--(3.85,5.18)--(3.85,4.86);
  \draw[black!55,line width=.65pt] (3.85,4.74)--(3.85,4.60)--(15.10,4.60);
  \foreach \x in {3.85,6.10,8.35,10.60,12.85,15.10}{
    \draw[flow,draw=black!55,line width=.65pt] (\x,4.60)--(\x,4.15);
  }
  \draw[flow,rounded corners=2pt] (10.0,5.83)--(10.0,4.80)--(1.60,4.80)--(1.60,4.15);

  \node[selected] (abc) at (1.60,3.78) {$ABC$};
  \node[candidate] (ab) at (3.85,3.78) {$AB$};
  \node[candidate] (bc) at (6.10,3.78) {$BC$};
  \node[candidate] (ac) at (8.35,3.78) {$AC$};
  \node[candidate] (ce) at (10.60,3.78) {$CE$};
  \node[selected] (de) at (12.85,3.78) {$DE$};
  \node[candidate] (be) at (15.10,3.78) {$BE$};
  \foreach \name/\reward/\shade in {abc/2/100,ab/1/60,bc/1/60,ac/1/60,ce/1/60,de/1/100,be/1/60}{
    \node[note,font=\fontsize{10}{11}\selectfont,text=black!\shade,anchor=south west,inner sep=1pt]
      at ([xshift=1pt,yshift=-1pt]\name.north east) {$\reward$};
  }
  \foreach \left/\right/\depth in {
    abc/ab/.60,abc/bc/.82,abc/ac/1.04,abc/ce/1.14,abc/be/1.58,
    ab/bc/.60,ab/ac/.82,ab/be/1.36,
    bc/ac/.60,bc/ce/.82,bc/be/1.14,
    ac/ce/.60,ce/de/.60,ce/be/.82,de/be/.60}{
    \draw[conflict] (\left.south)
      .. controls ($(\left.south)+(0,-\depth)$) and
                  ($(\right.south)+(0,-\depth)$) .. (\right.south);
  }

  \draw[frame,draw=black,line width=.75pt] (.65,.98) rectangle (6.35,1.82);
  \node[selected] (pabc) at (1.60,1.40) {$ABC$};
  \node[selected] (pde) at (4.10,1.40) {$DE$};
  \node[leaf] at (5.70,1.40) {$F$};
  \draw[flow] (abc.south)--(pabc.north);
  \draw[flow,rounded corners=2pt] (de.south)--(12.85,2.14)--(4.10,2.14)--(pde.north);
  \node[leaf] (a) at (.70,.10) {$A$};
  \node[leaf] (b) at (1.60,.10) {$B$};
  \node[leaf] (c) at (2.50,.10) {$C$};
  \node[leaf] (d) at (3.65,.10) {$D$};
  \node[leaf] (e) at (4.55,.10) {$E$};
  \foreach \child in {a,b,c}{\draw[treeedge] (pabc.south)--(\child.north);}
  \foreach \child in {d,e}{\draw[treeedge] (pde.south)--(\child.north);}
  \draw[flow] (6.50,1.40)--(7.35,1.40);
  \node[note,align=center,font=\fontsize{8}{9}\selectfont] at (6.75,.70) {Next\\round};

  \foreach \xx/\trial in {8.95/0,12.55/1}{
    \begin{scope}[shift={(\xx,1.03)}]
      \draw[frame] (-1.64,-.85) rectangle (1.64,.85);
      \node[candidate,draw=black,text=black,line width=.75pt]
        at (-.78,.35) {$ABC$};
      \node[candidate,draw=black,text=black,line width=.75pt]
        at (.78,.35) {$DE$};
      \node[leaf] at (0,-.42) {$F$};
      \ifnum\trial=0
        \node[candidate,draw=black,text=black,fill=black!12,line width=.75pt]
          at (-.78,.35) {$ABC$};
      \else
        \node[candidate,draw=black,text=black,fill=black!17,line width=.75pt]
          at (.78,.35) {$DE$};
        \draw[line width=1.05pt,rounded corners=11pt]
          (-1.54,-.03) rectangle (1.54,.75);
      \fi
    \end{scope}
  }
  \draw[flow] (10.63,1.03)--(10.87,1.03);
  \draw[flow] (14.25,1.03)--(14.90,1.03);
  \node[font=\fontsize{19}{20}\selectfont] at (15.70,1.03) {$\cdots$};
\end{tikzpicture}
\endgroup}
\caption{An example of Cluster-to-Tree Organization.}
\label{fig:m2-construction}
\end{figure}

\noindent\textbf{Multiway Candidates.}
Extending a compatible pair to include more nodes requires choosing which node to add next, yet exploring every possible extension order would be too costly.
To limit this search, we use an anchor node as a reference and order the remaining nodes by increasing pair cost with it.
Taking each frontier node in turn as an anchor explores different extension orders.
Whenever an anchor's lowest-cost pair is compatible, we start from that pair and add nodes sequentially in this order, so each multiway candidate consists of the anchor and a prefix of its ordered partners.

When adding node $u$ to a retained prefix $G$ to form $G^+=G\cup\{u\}$, we evaluate $J(\mathcal{Z}_t[G^+])$ and retain $G^+$ only if
\begin{equation}
 d_t(G^+)\leq\tau_t,\qquad
 J(\mathcal{Z}_t[G^+])-J(\mathcal{Z}_t[G])\leq\tau_t.
 \label{eq:m2-prefix-gate}
\end{equation}
The first condition bounds $d_t(G^+)$, which averages the objective change over the $w(G^+)$ removed groups.
However, a low-cost prefix $G$ can offset a large added cost $J(\mathcal{Z}_t[G^+])-J(\mathcal{Z}_t[G])$ in this average, so the second condition bounds this added cost directly by $\tau_t$.
Consequently, growth from an anchor stops at the first extension that fails either condition.
Together, the compatible pairs and retained prefixes form $\mathcal F_t$.

For example, in Figure~\ref{fig:m2-construction}, shaded nodes mark the anchor or newly added node.
Starting from anchor $A$, extending $AB$ to $ABC$ satisfies both conditions in~\eqref{eq:m2-prefix-gate}.
Next, adding $E$ satisfies $d_t(G^+)\leq\tau_t$, whereas its added cost exceeds $\tau_t$; thus, this extension is rejected and growth from anchor $A$ stops.
The six compatible pairs and the retained prefix $ABC$ therefore form the seven-candidate catalog in the middle of the figure.

\subsection{Greedy Tree Construction}
\label{sec:m2-construction}

\noindent\textbf{Motivation.}
The candidates in $\mathcal F_t$ satisfy the cost conditions but may share frontier nodes and therefore cannot all be selected together.
Since optimal selection is NP-hard (Theorem~\ref{thm:m2-packing-hard}), we use a greedy WSP algorithm to select disjoint candidates and update the tree across rounds.

\noindent\textbf{Greedy Set Packing.}
The objective in~\eqref{eq:m2-round-packing} maximizes the total reduction in group count.
To prioritize larger reductions and favor lower-cost candidates among ties, we sort $\mathcal F_t$ by decreasing weight $w(G)$ and break ties by smaller cost $d_t(G)$ and node identifiers.
Starting with an empty selection $\mathcal{A}_t = \varnothing$, we consider each candidate in this order and accept it only if it is disjoint from all previously selected candidates.

\Needspace{5\baselineskip}
\noindent\textbf{Tree Update.}
Given the selected candidates $\mathcal A_t$, we update the tree and current view as follows:
\begin{itemize}[leftmargin=*,labelsep=0.5em,itemsep=2pt,topsep=3pt,parsep=0pt]
 \item \textbf{Parent creation:}
For each selected candidate $G\in\mathcal A_t$, we create a parent node representing the merged cluster, while the nodes in $G$ remain as its children for expansion into finer views.
 \item \textbf{Frontier update:}
We replace the selected nodes with their parents and retain unselected nodes to form the next frontier $\mathcal U_{t+1}$ and its partition $\mathcal Z_{t+1}$, so
\begin{equation}
 m_{t+1}=m_t-W(\mathcal A_t).
 \label{eq:m2-next-count}
\end{equation}
\end{itemize}

\begin{algorithm}[t]
\footnotesize
\DontPrintSemicolon
\SetAlgoNlRelativeSize{-1}
\SetInd{0.4em}{0.8em}
\SetKwInput{KwIn}{Input}
\SetKwInput{KwOut}{Output}
\SetKw{Break}{break}
\SetKw{Continue}{continue}
\caption{Cluster-to-Tree Organization}
\label{alg:m2-adaptive}
\KwIn{Default partition $\mathcal Z_{\mathrm M}$; fitted parameters $\Psi_{\mathrm M}$.}
\KwOut{Tree $\mathcal H$ with the base clusters as leaves.}
$\mathcal H\leftarrow\mathrm{InitTree}(\mathcal Z_{\mathrm M})$; $\mathcal U\leftarrow\mathrm{Leaves}(\mathcal H)$; $\mathcal Z\leftarrow\mathcal Z_{\mathrm M}$\;
\While{$|\mathcal U|>1$}{
  \tcp{Pairwise candidates}
  $m\leftarrow|\mathcal U|$; $\mathcal P\leftarrow\mathrm{EvaluatePairs}(\mathcal Z,\mathcal U)$\;
  $D\leftarrow(d_{uv})_{\{u,v\}\subseteq\mathcal U}$; $\tau\leftarrow\operatorname{Quantile}_{m^{-1/2}}(D)$\;
  $\mathcal F\leftarrow\{G\mapsto\mathcal P[G]\mid G\in\mathcal P,\ d_G\leq\tau\}$\;
  \tcp{Multiway candidates}
  \ForEach{$a\in\mathcal U$}{
    $(u_1,\ldots,u_{m-1})\leftarrow\mathrm{Sort}(\mathcal U\setminus\{a\};d_{au},u)$\;
    \lIf{$d_{au_1}>\tau$}{\Continue}
    $(G,\Delta)\leftarrow(\{a,u_1\},\Delta_{au_1})$\;
    \ForEach{$u\in(u_2,\ldots,u_{m-1})$}{
      $G^+\leftarrow G\cup\{u\}$; $\Delta^+\leftarrow J(\mathcal Z[G^+])-J(\mathcal Z)$\;
      $d^+\leftarrow\Delta^+/w(G^+)$\;
      \lIf{$d^+>\tau$ \textnormal{or} $\Delta^+-\Delta>\tau$}{\Break}
      $\mathcal F[G^+]\leftarrow(\Delta^+,d^+)$\;
      $(G,\Delta)\leftarrow(G^+,\Delta^+)$\;
    }
  }
  \tcp{Greedy set packing}
  $\mathcal A\leftarrow\varnothing$\;
  \ForEach{$G\in\mathrm{Sort}(\mathcal F;-w(G),d_G,\mathrm{IDs}(G))$}{
    \lIf{$G\cap\bigl(\bigcup_{G'\in\mathcal A}G'\bigr)=\varnothing$}{$\mathcal A\leftarrow\mathcal A\cup\{G\}$}
  }
  \tcp{Tree update}
  $(\mathcal H,\mathcal U,\mathcal Z)\leftarrow\mathrm{UpdateTree}(\mathcal H,\mathcal U,\mathcal A)$\;
}
\Return{$\mathcal H$}\;
\end{algorithm}

For example, in Figure~\ref{fig:m2-construction}, $ABC$ is selected first because it reduces the group count by two.
Candidates sharing any node with $ABC$ are then skipped even if they have lower costs $d_t(G)$.
Next, the only remaining disjoint candidate $DE$ is selected to reduce the count by one more, whereas $F$ remains unchanged.

Across rounds, this process repeats on the updated frontier until a single root remains.
Because each round merges disjoint sets of frontier nodes and retains unselected nodes, every view remains a complete partition and each cluster is contained in a single cluster of the next broader view.
Moreover, whenever $m_t > 1$, the quantile threshold $\tau_t$ retains at least a minimum-cost pair; greedy selection therefore reduces the frontier size in every round and reaches a single root within $K_{\mathrm M}-1$ rounds.

Algorithm~\ref{alg:m2-adaptive} summarizes \textit{Cluster-to-Tree Organization}.
Given $\mathcal{Z}_{\mathrm{M}}$ and $\Psi_{\mathrm{M}}$, it initializes the tree $\mathcal{H}$ with the base clusters as leaves and sets them as the initial frontier (line~1).
While more than one frontier node remains (line~2), each round evaluates frontier pairs to set the threshold $\tau$ and retain compatible pairs (lines~3--5), extends them from each anchor into multiway candidates (lines~6--15), selects disjoint candidates via greedy set packing (lines~16--18), and updates the tree, frontier, and partition (line~19).
Finally, it returns the completed tree $\mathcal{H}$ (line~20).

\Needspace{6\baselineskip}
\noindent\textbf{Approximation Guarantee.}
At each round, greedy WSP selection satisfies the standard bound~\cite{chandra2001greedy} over $\mathcal{F}_t$.
\begin{modatheorem}[Packing Guarantee]
\label{thm:m2-packing-approx}
For a nonempty catalog $\mathcal{F}_t$, let $r_t=\max_{G\in\mathcal F_t}|G|$ and let $\mathrm{OPT}(\mathcal F_t)$ be the maximum total weight in~\eqref{eq:m2-round-packing}.
Greedy selection returns $W(\mathcal A_t)\geq\mathrm{OPT}(\mathcal F_t)/r_t$.
\end{modatheorem}
Appendix~C of the online full version~\cite{liu2026modafull} gives the proof of Theorem~\ref{thm:m2-packing-approx}.
Thus, the reduction in group count is at least $1/r_t$ times that of the optimal selection from the same catalog.

\noindent\textbf{Complexity.}
At a frontier of size $m_t$, we evaluate $O(m_t^2)$ pairs and at most $O(m_t)$ extensions for each of the $m_t$ anchors, which requires $O(m_t^2)$ candidate evaluations in total.
Let $C_{\mathrm{eval}}$ bound the cost of evaluating one candidate via~\eqref{eq:variational-cluster-score}.
Including candidate sorting and overlap checks, each round takes $O(m_t^2 C_{\mathrm{eval}}+m_t^3)$ time.
Summing over strictly decreasing frontier sizes yields $O(K_{\mathrm M}^3 C_{\mathrm{eval}}+K_{\mathrm M}^4)$ total time to construct the tree $\mathcal{H}$.

\section{Experimental Evaluation}
\label{sec:evaluation}

\subsection{Experimental Setup}
\label{sec:eval-setup}

\noindent\textbf{Datasets.}
Table~\ref{tab:datasets} summarizes the six evaluated schemas.
Five schemas come from the Schuyler benchmark~\citep{laskowski2025schuyler}, namely TPC-E~\citep{tpc2023tpce}, Stack Exchange~\citep{stackexchange_dump}, AdventureWorks~\citep{adventureworks}, MusicBrainz~\citep{swartz2002musicbrainz}, and Magento~\citep{magento}.
To evaluate scalability on a larger open-source system, we also include GitLab~\citep{gitlab} and derive its reference partition from developer-maintained feature-category documentation.

\begin{table}[t]
\centering
\caption{Statistics of the evaluated schemas.}
\label{tab:datasets}
\small
\begin{tabular}{@{}llrrr@{}}
\toprule
Schema & Domain & \#Tables & \#FKs & \(K_{\rm ref}\)\\
\midrule
TPC-E          & Financial trading & 30       & 39      & 3\\
Stack Exchange & Community Q\&A    & 29       & 56      & 8\\
AdventureWorks & Retail ERP        & 68       & 71      & 5\\
MusicBrainz    & Music metadata    & 337      & 597     & 26\\
Magento        & E-commerce        & 215      & 317     & 46\\
GitLab         & DevOps platform   & 1{,}113  & 1{,}876 & 87\\
\bottomrule
\end{tabular}
\end{table}

\noindent\textbf{Baselines.}
We compare \Ours with the state-of-the-art method \emph{Schuyler} and three baselines evaluated in its study~\citep{laskowski2025schuyler}.
\emph{ComDet} follows community-based table grouping~\citep{wang2012summarizing} and detects communities on the undirected foreign-key graph by greedy modularity maximization~\citep{clauset2004finding}.
\emph{Node2Vec}~\citep{grover2016node2vec} learns table embeddings from the foreign-key graph and clusters them using affinity propagation.
Inspired by iDisc~\citep{wu2008discovering}, \emph{ClustCom}~\citep{laskowski2025schuyler} combines graph-community and text-embedding partitions through weighted pairwise co-assignment scores and then applies affinity propagation to the aggregated scores.
\emph{Schuyler} generates table descriptions, fine-tunes an encoder using database-aware triplets, and clusters the learned representations using affinity propagation.
Appendix~D.1 of the online full version~\cite{liu2026modafull} gives their configurations.

\begin{table*}[t]
\centering
\caption{End-to-end functional clustering performance on six schemas (mean $\pm$ std over 10 runs) and runtime (RT, m:ss).
}
\label{tab:e2e}
\small
\setlength{\tabcolsep}{2.5pt}
\renewcommand{\arraystretch}{1.1}
\begin{tabular}{>{\columncolor{white}[2pt][2pt]}l *{12}{>{\columncolor{white}[2pt][2pt]}c}|*{3}{>{\columncolor{white}[2pt][2pt]}c}}
\toprule
Schema & \multicolumn{3}{c}{ComDet~\citep{wang2012summarizing}} & \multicolumn{3}{c}{Node2Vec~\citep{grover2016node2vec}} & \multicolumn{3}{c}{ClustCom~\citep{laskowski2025schuyler}} & \multicolumn{3}{c}{Schuyler~\citep{laskowski2025schuyler}} & \multicolumn{3}{|c}{\Ours (Ours)}\\
\cmidrule(lr){2-4}\cmidrule(lr){5-7}\cmidrule(lr){8-10}\cmidrule(lr){11-13}\cmidrule(lr){14-16}
 & ARI & AMI & RT & ARI & AMI & RT & ARI & AMI & RT & ARI & AMI & RT & ARI & AMI & RT\\
\midrule
TPC-E & \underline{0.398} & \underline{0.547} & 0:03 & 0.305\sd{.080} & 0.432\sd{.059} & 0:23 & 0.268\sd{.000} & 0.332\sd{.000} & 0:22 & 0.293\sd{.066} & 0.395\sd{.059} & 0:41 & \bestcell{0.489}\sd{.116} & \bestcell{0.603}\sd{.100} & 0:23\\
Stack Exchange & 0.350 & 0.467 & 0:02 & 0.325\sd{.144} & 0.512\sd{.127} & 0:23 & \underline{0.582\sd{.072}} & \underline{0.673\sd{.060}} & 0:24 & 0.534\sd{.034} & 0.604\sd{.037} & 0:42 & \bestcell{0.640}\sd{.048} & \bestcell{0.721}\sd{.032} & 0:29\\
Adv.\ Works & 0.302 & 0.443 & 0:05 & 0.289\sd{.036} & 0.442\sd{.036} & 0:47 & 0.247\sd{.005} & 0.403\sd{.003} & 0:45 & \underline{0.328\sd{.026}} & \underline{0.506\sd{.030}} & 1:07 & \bestcell{0.487}\sd{.045} & \bestcell{0.575}\sd{.036} & 0:50\\
MusicBrainz & 0.406 & 0.567 & 0:42 & \underline{0.439\sd{.041}} & 0.584\sd{.039} & 4:30 & 0.115\sd{.007} & 0.239\sd{.013} & 4:27 & 0.408\sd{.076} & \underline{0.585\sd{.055}} & 4:57 & \bestcell{0.576}\sd{.009} & \bestcell{0.707}\sd{.008} & 11:50\\
Magento & 0.179 & 0.480 & 0:21 & 0.423\sd{.018} & 0.612\sd{.016} & 2:39 & 0.498\sd{.058} & 0.608\sd{.060} & 2:34 & \bestcell{0.580}\sd{.014} & \bestcell{0.740}\sd{.010} & 3:05 & \underline{0.567\sd{.023}} & \underline{0.715\sd{.011}} & 2:41\\
GitLab & 0.089 & 0.304 & 2:59 & 0.134\sd{.021} & 0.381\sd{.009} & 24:49 & \underline{0.170\sd{.013}} & \underline{0.410\sd{.011}} & 26:24 & 0.034\sd{.008} & 0.140\sd{.025} & 26:43 & \bestcell{0.388}\sd{.011} & \bestcell{0.571}\sd{.006} & 19:20\\
\midrule
\rowcolor{tablesummary}[\tabcolsep][\tabcolsep]
\textit{Macro avg.} & 0.287 & 0.468 & 0:42 & 0.319 & 0.494 & 5:35 & 0.313 & 0.444 & 5:49 & \underline{0.363} & \underline{0.495} & 6:12 & \textbf{0.525} & \textbf{0.649} & 5:55\\
\rowcolor{tablesummary}[\tabcolsep][\tabcolsep]
\textit{Avg.\ rank} & 3.67 & 3.83 &  & 3.50 & 3.33 &  & 3.67 & 3.83 &  & 3.00 & 2.83 &  & \textbf{1.17} & \textbf{1.17} & \\
\bottomrule
\end{tabular}
\end{table*}

\begin{figure*}[!t]
\centering
\includegraphics[width=\textwidth]{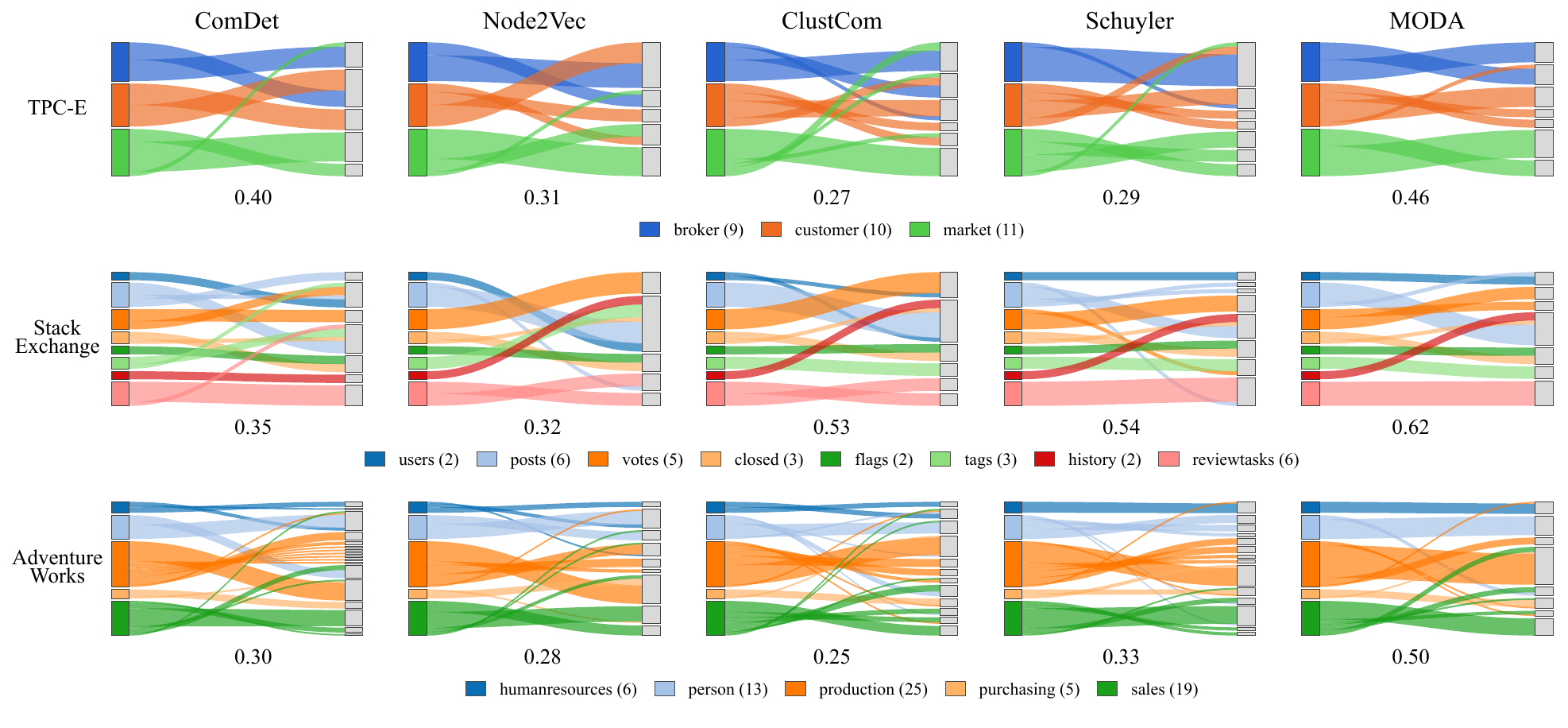}
\caption{Correspondence between predicted clusters and reference regions on TPC-E, Stack Exchange, and AdventureWorks.
Numbers below the panels are ARI values for the displayed partitions.
}
\Description{Sankey alignment plots for TPC-E (top), Stack Exchange (middle), and AdventureWorks (bottom), comparing ComDet, Node2Vec, ClustCom, Schuyler, and MODA. Each panel links reference regions to predicted clusters by shared-table count.}
\label{fig:alignment}
\end{figure*}

\noindent\textbf{Implementation Details.}
We use Qwen3-8B~\citep{qwen2025qwen3} to generate table descriptions and set the hub threshold to \(\theta=20\) for triplet construction.
We fine-tune all-mpnet-base-v2~\citep{sentencetransformersallmpnetv2} (\(d_0=768\)) for \(3\) epochs using triplet loss with margin \(\gamma=0.5\), batch size \(16\), learning rate \(2{\times}10^{-5}\), and \(10\%\) warmup.
\textit{Table-to-Cluster Formation} uses \(\kappa_0=5\), \(q=3\), \(a_0=1\), and \(\varepsilon=10^{-5}\) across all schemas.
Each stochastic method is run \(10\) times with independently generated descriptions on an NVIDIA A800 (\(80\)\,GB) GPU.

\noindent\textbf{Metrics.}
Following prior work~\citep{laskowski2025schuyler}, we evaluate default partitions against reference partitions using the adjusted Rand index (ARI)~\citep{hubert1985comparing} and adjusted mutual information (AMI)~\citep{vinh2010information}, with ARI as the primary metric.
For multi-granularity views, existing benchmarks provide only a single flat reference partition rather than ground-truth hierarchies, so valid coarsening across reference clusters can lower agreement with that partition.
We therefore complement ARI and AMI at matched group counts with structural and semantic criteria.
First, directed modularity $Q$~\citep{leicht2008directed} measures whether within-group foreign-key references in a view $\mathcal{V}$ exceed the level expected from table degrees.
With $M = |\mathcal{E}|$, adjacency $A_{ij}$, out-degree $d_i = \sum_j A_{ij}$, and in-degree $d_j^{\mathrm{in}} = \sum_i A_{ij}$, we define
\begin{equation}
Q = \frac{1}{M}\sum_{C \in \mathcal{V}} \sum_{i,j \in C} \left(A_{ij} - \frac{d_i d_j^{\mathrm{in}}}{M}\right).
\label{eq:directed-modularity}
\end{equation}
Second, because structural cohesion alone does not guarantee shared functionality, we adopt the LLM-as-a-judge approach~\citep{zheng2023judging,tan2026biomedhop} and use DeepSeek-V3~\citep{deepseekai2024deepseekv3} to assess \emph{functional compatibility}.
Given schema metadata grouped by anonymous base cluster, the judge rates on a 1--5 scale how well a specific function or subsystem explains each group's complementary roles, or flags insufficient evidence.
The full judge prompt appears in Appendix~D.2 of the online full version~\cite{liu2026modafull}.
Excluding groups flagged in any of three shuffled runs yields the scored set $\mathcal{S} \subseteq \mathcal{V}$, where we weight each group's mean score $\bar{\ell}_C$ by table count $|C|$:
\begin{equation}
\mathrm{LLM} = \frac{\sum_{C \in \mathcal{S}} |C|\,\bar{\ell}_C}{\sum_{C \in \mathcal{S}} |C|}.
\label{eq:llm-score}
\end{equation}

\subsection{Overall Performance}
\label{sec:e2e}

\noindent\textbf{Exp-1: Functional Clustering.}
Table~\ref{tab:e2e} compares \Ours with four baselines across six schemas.
\Ours achieves the highest macro ARI (\(0.525\)) and AMI (\(0.649\)), outperforming the strongest baseline Schuyler by \(45\%\) and \(31\%\), and ranks first in ARI on five of the six schemas.
The gain is most pronounced on the largest schema, GitLab (\(1{,}113\) tables), where \Ours more than doubles the ARI of the best baseline ClustCom (\(0.388\) versus \(0.170\)) and infers \(78.6\) clusters against \(87\) reference clusters; by contrast, Schuyler severely over-merges the schema and other baselines fragment it.
Similarly, on Stack Exchange (Figure~\ref{fig:alignment}), \Ours cleanly recovers functional modules such as all six \texttt{reviewtasks} tables, whereas Node2Vec and ClustCom split this module across clusters and Schuyler merges it with \texttt{posttypes} from \texttt{posts}.
See Appendix~E of the online full version~\cite{liu2026modafull} for the other three schemas.

\begin{figure}[t]
\centering
\includegraphics[width=\columnwidth]{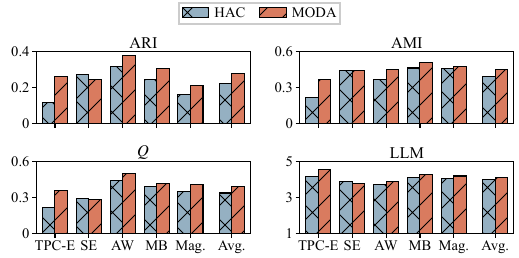}
\caption{Functional-view quality at matched group counts across five schemas.}
\label{fig:view-quality-bars}
\Description{Grouped bars compare HAC and MODA on ARI, AMI, directed modularity, and LLM score for each schema and the five-schema average.}
\end{figure}

\begin{figure}[t]
\centering
\includegraphics[width=\columnwidth]{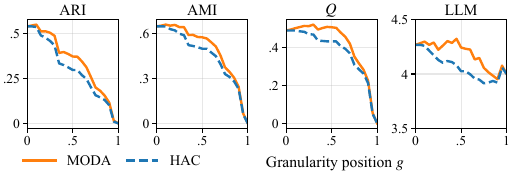}
\caption{Functional-view quality across granularities.}
\Description{Four panels compare MODA and HAC on macro ARI, AMI, directed modularity, and LLM score from the default partition to the root, at matched group counts on five schemas.}
\label{fig:view-quality-granularity}
\end{figure}

\noindent\textbf{Exp-2: Functional Views.}
\label{sec:eval-hierarchy}
To evaluate how methods organize the same base clusters across granularities, we compare \textit{Cluster-to-Tree Organization} on the five schemas in the Schuyler benchmark~\citep{laskowski2025schuyler} against average-linkage hierarchical agglomerative clustering (HAC)~\citep{mullner2011modern} over base-cluster centroids in the same fine-tuned representation space.
We report all four metrics on these five schemas because some coarse GitLab groups would require the LLM judge to assess the metadata of more than 800 tables in a single prompt.
Unlike \Ours, HAC merges clusters by centroid similarity alone without scoring foreign-key connections or re-inferring roles during merging.
From the same $\mathcal{Z}_{\mathrm M}$, both methods are evaluated at every intermediate group count ($1 < m < K_{\mathrm M}$) of \Ours.
As shown in Figure~\ref{fig:view-quality-bars}, \Ours improves macro ARI by \(27\%\), AMI by \(15\%\), and directed modularity \(Q\) by \(17\%\) over HAC.
Its macro LLM-judged compatibility score is \(4.141\), compared with \(3.991\) for HAC.
\Ours scores higher on all four metrics on TPC-E, AdventureWorks, MusicBrainz, and Magento, while HAC scores higher on Stack Exchange, with nearly identical AMI.
Figure~\ref{fig:view-quality-granularity} further tracks all four metrics across $g = (K_{\mathrm M} - m)/(K_{\mathrm M} - 1)$ from $\mathcal{Z}_{\mathrm M}$ ($g=0$) to the root.

\noindent\textbf{Exp-3: Efficiency.}
\label{sec:efficiency}
Table~\ref{tab:e2e} reports the end-to-end runtime.
On the four schemas with up to \(215\) tables, \Ours finishes within \(0{:}23\)--\(2{:}41\) and runs faster than Schuyler, whereas on MusicBrainz it takes \(11{:}50\).
On the largest schema, GitLab, \Ours finishes in \(19{:}20\) and runs faster than Node2Vec, ClustCom, and Schuyler while achieving substantially higher accuracy.
In addition, \textit{Cluster-to-Tree Organization} constructs the complete multi-granularity tree in $0.50$\,s per schema on average on a single CPU thread, compared with $0.001$\,s for HAC and $0.51$\,s for PairJ, a variant that optimizes the same objective $J$ but merges only the lowest-cost pair per round.

\begin{figure}[t]
\centering
\includegraphics[width=\columnwidth]{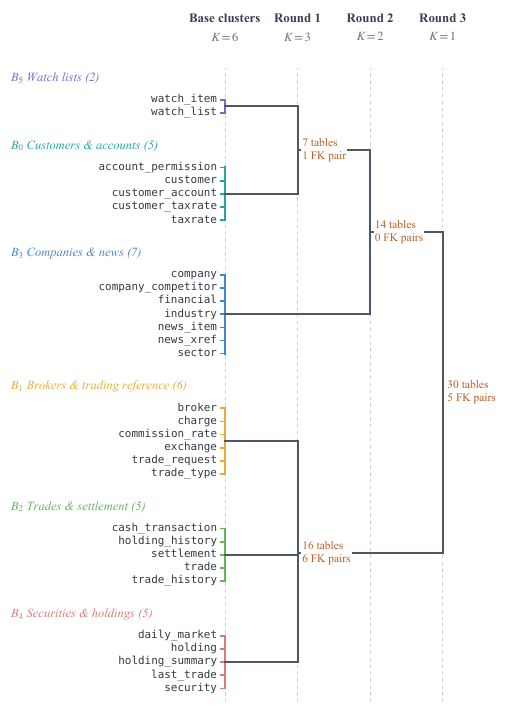}
\caption{Functional view tree built by \Ours on TPC-E.}
\label{fig:view-tpce}
\end{figure}

\noindent\textbf{Case Study.}
Figure~\ref{fig:view-tpce} illustrates the functional view tree built by \Ours on TPC-E.
In the first round, \Ours organizes the six base clusters into three broader groups.
Specifically, it merges brokers, trades, and securities into a \(16\)-table trading group linked by six foreign-key pairs (such as \texttt{trade}\(\rightarrow\)\texttt{security}), combines customer accounts with watch lists into a \(7\)-table customer group, and leaves the companies-and-news cluster unchanged.
Because base clusters remain as children, users can expand any high-level group into finer functional modules without reassigning tables.

\begin{table}[t]
\centering
\caption{Ablation of Table-to-Cluster Formation (mean ARI over 10 runs). Alternative clustering models use the same fine-tuned representations. SE: Stack Exchange; AW: AdventureWorks; MB: MusicBrainz; Mag.: Magento.}
\label{tab:m1-ablation}
\small
\renewcommand{\arraystretch}{1.06}
\fittabular{\columnwidth}{14}{@{}l>{\columncolor{white}[\fitov][\fitov]}c>{\columncolor{white}[\fitov][\fitov]}c>{\columncolor{white}[\fitov][\fitov]}c>{\columncolor{white}[\fitov][\fitov]}c>{\columncolor{white}[\fitov][\fitov]}c>{\columncolor{white}[\fitov][\fitov]}c>{\columncolor{tablesummary}[\fitov][0pt]}c@{}}{%
\toprule
Method & TPC-E & SE & AW & MB & Mag. & GitLab & Avg.\\
\midrule
\Ours & \cellcolor{tablebest}\textbf{0.489} & \cellcolor{tablebest}\textbf{0.640} & \cellcolor{tablebest}\textbf{0.487} & \cellcolor{tablebest}\textbf{0.576} & \underline{0.567} & \cellcolor{tablebest}\textbf{0.388} & \cellcolor{tablebest}\textbf{0.525}\\
\midrule
\multicolumn{8}{@{}l@{}}{\textit{Replacing the clustering model}}\\
AP & 0.337 & 0.534 & 0.391 & 0.505 & \cellcolor{tablebest}\textbf{0.615} & 0.282 & 0.444\\
GMM & 0.347 & 0.532 & 0.344 & \underline{0.564} & 0.497 & 0.301 & 0.431\\
DBSCAN & 0.138 & 0.314 & 0.136 & 0.120 & 0.285 & 0.187 & 0.197\\
OPTICS & 0.189 & 0.351 & 0.156 & 0.211 & 0.521 & 0.156 & 0.264\\
\midrule
\multicolumn{8}{@{}l@{}}{\textit{Removing components of \Ours}}\\
w/o Role & 0.417 & 0.578 & \underline{0.452} & 0.554 & 0.544 & 0.318 & \underline{0.477}\\
w/o Triplet & \underline{0.434} & \underline{0.590} & 0.365 & 0.425 & 0.531 & \underline{0.365} & 0.452\\
w/o Both & 0.379 & 0.551 & 0.293 & 0.196 & 0.513 & 0.349 & 0.380\\
\bottomrule
}
\end{table}

\subsection{Ablation Study}
\label{sec:ablations}

\noindent\textbf{Exp-4: Clustering Algorithms.}
Using the same fine-tuned table representations, we compare the partitioning stage of \Ours with classical clustering algorithms, including affinity propagation (AP)~\citep{frey2007affinity}, a spherical Gaussian mixture model (GMM), DBSCAN~\citep{ester1996density}, and OPTICS~\citep{ankerst1999optics}.
As shown in Table~\ref{tab:m1-ablation}, \Ours improves macro ARI by \(18\%\) over the strongest alternative AP; thus, the learned representations alone do not explain the clustering gains.
Moreover, even when \(k\)-means~\citep{lloyd1982least} and TableDC~\citep{rauf2025tabledc} are supplied with the exact cluster count \(K_{\mathrm M}\) inferred by \Ours in each run, they reach only \(0.475\) and \(0.427\) in macro ARI versus \(0.525\) for \Ours.
Therefore, evaluating complete partitions under our compatibility objective yields more accurate cluster membership.

\noindent\textbf{Exp-5: Contextual Roles and Triplet Fine-Tuning.}
Table~\ref{tab:m1-ablation} evaluates contextual roles and triplet fine-tuning in a two-by-two ablation.
Specifically, w/o Role removes both the latent roles and their foreign-key scoring term, whereas w/o Triplet uses unadapted embeddings of the same table descriptions.
Removing either component lowers mean ARI on all six schemas, and removing both drops macro ARI from \(0.525\) to \(0.380\).
Contextual roles raise macro ARI from \(0.380\) to \(0.452\) on unadapted embeddings and from \(0.477\) to \(0.525\) after triplet fine-tuning; the latter gain is smaller because fine-tuning already captures local foreign-key cues.

\noindent\textbf{Exp-6: Representation Learning.}
Table~\ref{tab:factorial} pairs three table representations with either AP or the \Ours clustering model using the same generated descriptions.
AP follows the configuration used in Exp-4 for all three representations.
Compared with the unadapted encoder, our fine-tuning improves macro ARI by \(27\%\) under AP and \(16\%\) under \Ours, yielding the highest ARI and AMI under both clustering methods.
Moreover, the \Ours clustering model consistently outperforms AP across all three representations.
By contrast, Schuyler's fine-tuning improves AP over the unadapted encoder but lowers ARI under \Ours, whereas our foreign-key-guided fine-tuning benefits both methods.

\begin{table}[t]
\centering
\caption{Comparison of table representations and clustering algorithms across six schemas (macro ARI / AMI).}
\label{tab:factorial}
\small
\setlength{\tabcolsep}{4pt}
\renewcommand{\arraystretch}{1.06}
\fittabular{0.9\columnwidth}{4}{@{}l>{\columncolor{white}[\fitov][\fitov]}c>{\columncolor{white}[\fitov][0pt]}c@{}}{%
\toprule
Representation & AP & \Ours\\
\midrule
Unadapted encoder & 0.349 / 0.495 & \underline{0.452} / 0.517\\
Schuyler representations & \underline{0.368} / \underline{0.502} & 0.398 / \underline{0.538}\\
\Ours representations & \cellcolor{tablebest}\textbf{0.444} / \textbf{0.579} & \cellcolor{tablebest}\textbf{0.525} / \textbf{0.649}\\
\bottomrule
}
\end{table}

\noindent\textbf{Exp-7: Merge Strategies for Tree Construction.}
We compare how \Ours and PairJ merge the same base clusters on the five benchmark schemas.
Compared with PairJ, \Ours reduces the average number of intermediate views by \(72\%\) and tree height by \(31\%\), with lower macro ARI, AMI, and \(Q\) but higher LLM-judged compatibility (\(4.141\) versus \(3.860\)) at matched group counts.
Specifically, adaptive pair screening with disjoint packing already cuts intermediate views by \(56\%\), and adding multiway candidates with weight-ordered selection reduces them by a further \(36\%\).
By contrast, ranking candidates by raw cost \(d_t(G)\) rather than weight \(w(G)\) never selects any multiway candidate in any run and degenerates to pair-only trees; thus, multiway candidates require size-weighted selection to be effective.
Finally, in the \(54\) rounds where exact weighted set packing is tractable,
our greedy algorithm attains a mean approximation ratio of \(0.982\)
and finds the exact optimum in \(51\) rounds.

\subsection{Parameter Sensitivity}
\label{sec:parameter-sensitivity}

\begin{figure}[t]
\centering
\includegraphics[width=0.96\columnwidth]{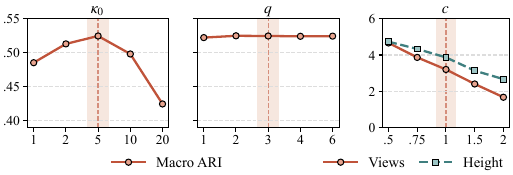}
\caption{Parameter sensitivity of \Ours.}
\Description{Three panels show macro ARI as kappa zero and the role dimension q vary, and mean intermediate views and tree height as c varies.}
\label{fig:sensitivity}
\end{figure}

\noindent\textbf{Exp-8.}
Figure~\ref{fig:sensitivity} evaluates the sensitivity of \Ours to the cluster-center shrinkage strength \(\kappa_0\), the role dimension \(q\), and a scaling factor \(c\) in the generalized quantile level \(\alpha_t=\min\{1,c\,m_t^{-1/2}\}\) (default \(c=1\)).
Increasing \(\kappa_0\) coarsens the partition from \(44.9\) to \(14.6\) discovered clusters on average, and macro ARI peaks at the default \(\kappa_0=5\).
By contrast, performance remains stable across role dimensions, with macro ARI between \(0.522\) and \(0.525\) for \(q\in\{1,2,3,4,6\}\).
In tree construction, increasing \(c\) raises \(\alpha_t\) and relaxes \(\tau_t\), reducing both intermediate views and tree height.

\section{Related Work}
\label{sec:related}

\noindent\textbf{Schema Summarization.}
Schema summaries expose large schemas through abstract elements, representative tables, or selected connections.
Schema abstraction emphasizes element importance and information coverage~\citep{yu2006schema}, while representative-based summaries balance table importance and distance to representatives under a fixed summary size~\citep{yang2009summarizing}.
Query-oriented summaries instead preserve informative join paths between user-specified tables within a size budget~\citep{yang2011summary}.
In addition, evidence for grouping tables can extend beyond schema topology and instance content to database documentation~\citep{yasir2012exploiting} or query logs~\citep{wang2019graphpartition}.
Furthermore, hierarchical summaries organize subject groups into broader navigation domains using data-instance overlap~\citep{wang2012summarizing}.

\noindent\textbf{Table Clustering.}
iDisc~\citep{wu2008discovering} discovers topical table groups by aggregating clusterings from schema and instance representations.
More recently, TableDC~\citep{rauf2025tabledc} jointly learns latent table representations and cluster assignments for schema inference.
Meanwhile, EmTT~\citep{wu2025taxonomy} and EmSI~\citep{wu2026conceptual} use language-model embeddings to group tables by entity type and infer type hierarchies.
However, these hierarchies describe entity types rather than combinations of tables serving broader functions.
For functional cluster discovery, Schuyler~\citep{laskowski2025schuyler} learns table-description embeddings through database-aware triplets and applies affinity propagation to group tables, yet it still clusters tables by similarity alone and outputs only a single partition.

\section{Conclusion}
\label{sec:conclusion}

In this paper, we present \Ours, a two-phase framework for functional cluster discovery across granularities.
In the \textit{Table-to-Cluster Formation} phase, we infer a default partition under a probabilistic compatibility model in which latent contextual roles jointly explain within-cluster semantic variation and outgoing foreign-key references.
In the \textit{Cluster-to-Tree Organization} phase, we adaptively generate pairwise and multiway cluster combinations under the resulting objective and construct a tree supporting multi-granularity views via greedy weighted set packing.
Experiments across six schemas demonstrate that \Ours substantially outperforms existing baselines and yields coherent functional views.

\clearpage
\bibliographystyle{ACM-Reference-Format}
\balance
\bibliography{references}

@misc{liu2026modafull,
  author = {Shiyuan Liu and Jianwei Wang and Xuemin Lin and Lu Qin and Wenjie Zhang and Ying Zhang},
  title = {{MODA}: Online Full Version},
  year = {2026},
  howpublished = {\url{https://github.com/T-Lab/MODA/tree/main/full_version}},
}

@article{laskowski2025schuyler,
  title={Schuyler: self-supervised clustering of tables in relational databases},
  author={Laskowski, Lukas and Panse, Fabian and Hladik, Michael and Portisch, Jan and Naumann, Felix},
  journal={Proceedings of the VLDB Endowment},
  volume={19},
  number={4},
  pages={657--669},
  year={2025},
  publisher={VLDB Endowment}
}

@article{frey2007affinity,
  title={Clustering by passing messages between data points},
  author={Frey, Brendan J and Dueck, Delbert},
  journal={science},
  volume={315},
  number={5814},
  pages={972--976},
  year={2007},
  publisher={American Association for the Advancement of Science}
}

@article{reimers2019sentencebert,
  title={Sentence-bert: Sentence embeddings using siamese bert-networks},
  author={Reimers, N},
  journal={arXiv preprint arXiv:1908.10084},
  year={2019}
}

@article{hubert1985comparing,
  title={Comparing partitions},
  author={Hubert, Lawrence and Arabie, Phipps},
  journal={Journal of classification},
  volume={2},
  number={1},
  pages={193--218},
  year={1985},
  publisher={Springer}
}

@article{vinh2010information,
  author    = {Vinh, Nguyen Xuan and Epps, Julien and Bailey, James},
  title     = {Information Theoretic Measures for Clusterings Comparison: Variants, Properties, Normalization and Correction for Chance},
  journal   = {Journal of Machine Learning Research},
  volume    = {11},
  pages     = {2837--2854},
  year      = {2010},
}

@article{yang2009summarizing,
title={Summarizing relational databases},
author={Yang, Xiaoyan and Procopiuc, Cecilia M and Srivastava, Divesh},
journal={Proceedings of the VLDB Endowment},
volume={2},
number={1},
pages={634--645},
year={2009},
publisher={VLDB Endowment}
}

@article{clauset2004finding,
title={Finding community structure in very large networks},
author={Clauset, Aaron and Newman, Mark EJ and Moore, Cristopher},
journal={Physical Review E},
volume={70},
number={6},
pages={066111},
year={2004},
publisher={APS}
}

@inproceedings{grover2016node2vec,
title={{node2vec}: Scalable feature learning for networks},
author={Grover, Aditya and Leskovec, Jure},
booktitle={Proceedings of the 22nd ACM SIGKDD International Conference on Knowledge Discovery and Data Mining},
pages={855--864},
year={2016}
}

@article{wang2012summarizing,
title={Summarizing large-scale database schema using community detection},
author={Wang, Xue and Zhou, Xuan and Wang, Shan},
journal={Journal of Computer Science and Technology},
volume={27},
number={3},
pages={515--526},
year={2012},
publisher={Springer}
}

@article{swartz2002musicbrainz,
title={{MusicBrainz}: A semantic web service},
author={Swartz, Aaron},
journal={IEEE Intelligent Systems},
volume={17},
number={1},
pages={76--77},
year={2002},
publisher={IEEE}
}

@techreport{tpc2023tpce,
  author      = {{Transaction Processing Performance Council}},
  title       = {{TPC} Benchmark {E}, Standard Specification, Version 1.14.0},
  institution = {TPC},
  year        = {2023},
}

@techreport{murphy2007conjugate,
  author      = {Murphy, Kevin P.},
  title       = {Conjugate {Bayesian} Analysis of the {Gaussian} Distribution},
  institution = {University of British Columbia},
  year        = {2007},
}

@misc{stackexchange_dump,
  author       = {{Stack Exchange}},
  title        = {Stack Exchange Data Dump},
  howpublished = {\url{https://archive.org/details/stackexchange}},
  lastaccessed = {September 2026},
}

@misc{adventureworks,
  author       = {{Microsoft}},
  title        = {{AdventureWorks} Sample Databases},
  howpublished = {\url{https://github.com/microsoft/sql-server-samples}},
  lastaccessed = {September 2026},
}

@misc{magento,
  author       = {{Adobe}},
  title        = {{Magento} Open Source},
  howpublished = {\url{https://github.com/magento/magento2}},
  lastaccessed = {September 2026},
}

@misc{gitlab,
  author       = {{GitLab Inc.}},
  title        = {{GitLab}},
  howpublished = {\url{https://gitlab.com/gitlab-org/gitlab}},
  lastaccessed = {September 2026},
}

@article{liu2026hyperjoin,
title={{HyperJoin}: {LLM}-augmented Hypergraph Link Prediction for Joinable Table Discovery},
author={Liu, Shiyuan and Wang, Jianwei and Lin, Xuemin and Qin, Lu and Zhang, Wenjie and Zhang, Ying},
journal={arXiv preprint arXiv:2601.01015},
year={2026}
}

@article{sjoberg1993quantifying,
title={Quantifying schema evolution},
author={Sj{\o}berg, Dag},
journal={Information and Software Technology},
volume={35},
number={1},
pages={35--44},
year={1993},
publisher={Elsevier}
}

@article{zhang2010multi,
title={On multi-column foreign key discovery},
author={Zhang, Meihui and Hadjieleftheriou, Marios and Ooi, Beng Chin and Procopiuc, Cecilia M and Srivastava, Divesh},
journal={Proceedings of the VLDB Endowment},
volume={3},
number={1-2},
pages={805--814},
year={2010},
publisher={VLDB Endowment}
}

@article{yang2011summary,
title={Summary graphs for relational database schemas},
author={Yang, Xiaoyan and Procopiuc, Cecilia M and Srivastava, Divesh},
journal={Proceedings of the VLDB Endowment},
volume={4},
number={11},
pages={899--910},
year={2011},
publisher={VLDB Endowment}
}

@inproceedings{wu2008discovering,
title={Discovering topical structures of databases},
author={Wu, Wensheng and Reinwald, Berthold and Sismanis, Yannis and Manjrekar, Rajesh},
booktitle={Proceedings of the 2008 ACM SIGMOD International Conference on Management of Data},
pages={1019--1030},
year={2008}
}

@article{rauf2025tabledc,
title={{TableDC}: Deep Clustering for Tabular Data},
author={Rauf, Hafiz Tayyab and Freitas, Andre and Paton, Norman William},
journal={Proceedings of the ACM on Management of Data},
volume={3},
number={3},
pages={1--28},
year={2025},
publisher={ACM, New York, NY, USA}
}

@inproceedings{wu2025taxonomy,
  title={Taxonomy inference for tabular data using large language models},
  author={Wu, Zhenyu and Chen, Jiaoyan and Paton, Norman W},
  booktitle={European Semantic Web Conference},
  pages={403--422},
  year={2025},
  organization={Springer}
}

@article{wu2026conceptual,
  title={Conceptual schema inference for tabular datasets using large language models},
  author={Wu, Zhenyu and Chen, Jiaoyan and Paton, Norman W},
  journal={The VLDB Journal},
  volume={35},
  number={5},
  pages={46},
  year={2026},
  publisher={Springer}
}

@article{chandra2001greedy,
  title={Greedy local improvement and weighted set packing approximation},
  author={Chandra, Barun and Halld{\'o}rsson, Magn{\'u}s M},
  journal={Journal of Algorithms},
  volume={39},
  number={2},
  pages={223--240},
  year={2001},
  publisher={Elsevier}
}

@article{leicht2008directed,
title={Community structure in directed networks},
author={Leicht, Elizabeth A and Newman, Mark EJ},
journal={Physical Review Letters},
volume={100},
number={11},
pages={118703},
year={2008},
publisher={APS}
}

@article{zheng2023judging,
title={Judging {LLM}-as-a-Judge with {MT-Bench} and {Chatbot Arena}},
author={Zheng, Lianmin and Chiang, Wei-Lin and Sheng, Ying and Zhuang, Siyuan and Wu, Zhanghao and Zhuang, Yonghao and Lin, Zi and Li, Zhuohan and Li, Dacheng and Xing, Eric and others},
journal={Advances in Neural Information Processing Systems},
volume={36},
pages={46595--46623},
year={2023}
}

@inproceedings{ester1996density,
  author = {Martin Ester and Hans-Peter Kriegel and J{\"o}rg Sander and Xiaowei Xu},
  title = {A Density-Based Algorithm for Discovering Clusters in Large Spatial Databases with Noise},
  booktitle = {Proceedings of the Second International Conference on Knowledge Discovery and Data Mining},
  pages = {226--231},
  publisher = {AAAI Press},
  year = {1996}
}

@article{ankerst1999optics,
title={OPTICS: Ordering points to identify the clustering structure},
author={Ankerst, Mihael and Breunig, Markus M and Kriegel, Hans-Peter and Sander, J{\"o}rg},
journal={ACM SIGMOD Record},
volume={28},
number={2},
pages={49--60},
year={1999},
publisher={ACM, New York, NY, USA}
}

@article{lloyd1982least,
title={Least squares quantization in {PCM}},
author={Lloyd, Stuart},
journal={IEEE Transactions on Information Theory},
volume={28},
number={2},
pages={129--137},
year={1982},
publisher={IEEE}
}

@article{mullner2011modern,
title={Modern hierarchical, agglomerative clustering algorithms},
author={M{\"u}llner, Daniel},
journal={arXiv preprint arXiv:1109.2378},
year={2011}
}

@article{qwen2025qwen3,
title={{Qwen3} Technical Report},
author={Yang, An and Li, Anfeng and Yang, Baosong and Zhang, Beichen and Hui, Binyuan and Zheng, Bo and Yu, Bowen and Gao, Chang and Huang, Chengen and Lv, Chenxu and others},
journal={arXiv preprint arXiv:2505.09388},
year={2025}
}

@article{deepseekai2024deepseekv3,
title={{DeepSeek-V3} Technical Report},
author={Liu, Aixin and Feng, Bei and Xue, Bing and Wang, Bingxuan and Wu, Bochao and Lu, Chengda and Zhao, Chenggang and Deng, Chengqi and Zhang, Chenyu and Ruan, Chong and others},
journal={arXiv preprint arXiv:2412.19437},
year={2024}
}

@misc{sentencetransformersallmpnetv2,
  author = {{Sentence Transformers}},
  title = {{all-mpnet-base-v2}: Model Card},
  howpublished = {\url{https://huggingface.co/sentence-transformers/all-mpnet-base-v2}},
  lastaccessed = {November 4, 2026}
}

@inproceedings{yu2006schema,
  title={Schema summarization},
  author={Yu, Cong and Jagadish, HV},
  booktitle={Proceedings of the 32nd International Conference on Very Large Data Bases},
  pages={319--330},
  year={2006}
}

@inproceedings{yasir2012exploiting,
title={Exploiting schema and documentation for summarizing relational databases},
author={Yasir, Ammar and Kumara Swamy, Mittapally and Krishna Reddy, Polepalli},
booktitle={International Conference on Big Data Analytics},
pages={77--90},
year={2012},
organization={Springer}
}

@article{wang2019graphpartition,
title={Summarizing database schema based on graph partition},
author={Wang, Yingqi and Zhou, Lianke and Wang, Nianbin},
journal={Multimedia Tools and Applications},
volume={78},
number={8},
pages={10077--10096},
year={2019},
publisher={Springer}
}

@inproceedings{jagadish2007making,
  title={Making database systems usable},
  author={Jagadish, HV and Chapman, Adriane and Elkiss, Aaron and Jayapandian, Magesh and Li, Yunyao and Nandi, Arnab and Yu, Cong},
  booktitle={Proceedings of the 2007 ACM SIGMOD International Conference on Management of Data},
  pages={13--24},
  year={2007}
}

@article{rahm2001survey,
  title={A survey of approaches to automatic schema matching},
  author={Rahm, Erhard and Bernstein, Philip A},
  journal={The VLDB Journal},
  volume={10},
  number={4},
  pages={334--350},
  year={2001},
  publisher={Springer}
}

@inproceedings{linares2016documenting,
  title={Documenting database usages and schema constraints in database-centric applications},
  author={Linares-V{\'a}squez, Mario and Li, Boyang and Vendome, Christopher and Poshyvanyk, Denys},
  booktitle={Proceedings of the 25th International Symposium on Software Testing and Analysis},
  pages={270--281},
  year={2016}
}

@article{curino2008graceful,
  title={Graceful database schema evolution: the {PRISM} workbench},
  author={Curino, Carlo and Moon, Hyun Jin and Zaniolo, Carlo},
  journal={Proceedings of the VLDB Endowment},
  volume={1},
  number={1},
  pages={761--772},
  year={2008}
}

@inproceedings{qiu2013empirical,
  title={An empirical analysis of the co-evolution of schema and code in database applications},
  author={Qiu, Dong and Li, Bixin and Su, Zhendong},
  booktitle={Proceedings of the 2013 9th Joint Meeting on Foundations of Software Engineering},
  pages={125--135},
  year={2013}
}

@article{lian2026coeusbi,
title={CoeusBI: A Comprehensive Interactive Business Intelligence System Powered by LLMs at Baidu},
author={Lian, Jingjing and Li, Chaofan and Shao, Yingxia and Wang, Ming and Dong, Yang and Liu, Xinyi and Zhang, Wei and Gui, Chaoxian and Wan, Tianqi and Dong, Ming},
journal={Proceedings of the VLDB Endowment},
volume={19},
number={12},
pages={4076--4088},
year={2026},
publisher={VLDB Endowment}
}

@article{tripathi2026tursio,
title={Tursio for Credit Unions: Structured Data Search with Automated Context Graphs},
author={Tripathi, Shivani and Shetye, Ravi and Qiao, Shi and Jindal, Alekh},
journal={arXiv preprint arXiv:2603.07304},
year={2026}
}

@article{hu2026opensql,
title={OpenSQL: Data-Efficient Text-to-SQL for Open-Source LLMs via Synthesized Intermediate Supervision},
author={Hu, Ruilin and Luo, Yuyu and Li, Guoliang and Wu, Shuangqiao and Luo, Yun},
journal={Proceedings of the VLDB Endowment},
volume={19},
number={7},
pages={1628--1642},
year={2026},
publisher={VLDB Endowment}
}

@article{daviran2025sql,
title={Sql-exchange: Transforming sql queries across domains},
author={Daviran, Mohammadreza and Lin, Brian and Rafiei, Davood},
journal={arXiv preprint arXiv:2508.07087},
year={2025}
}

@inproceedings{zhou2026evosql,
title={{EvoSQL}: Memory-Augmented Critic-Generator Co-Evolution for Text-to-{SQL}},
author={Zhou, Jiawei and Wang, Jianwei and Zhou, Chenyu and Shi, Chaojian and Dong, Ming and Wang, Kai},
booktitle={Findings of the Association for Computational Linguistics: EMNLP 2026},
year={2026}
}

@inproceedings{chen2026empowering,
title={Empowering Tabular Data Preparation with Language Models: Why and How?},
author={Chen, Mengshi and Sun, Yuxiang and Li, Tengchao and Wang, Jianwei and Wang, Kai and Zhang, Wenjie and Zhang, Ying and Lin, Xuemin},
booktitle={Proceedings of the Annual Meeting of the Association for Computational Linguistics (ACL)},
year={2026}
}

@article{wang2025imputation,
title={On {LLM}-Enhanced Mixed-Type Data Imputation with High-Order Message Passing},
author={Wang, Jianwei and Wang, Kai and Zhang, Ying and Zhang, Wenjie and Xu, Xiwei and Lin, Xuemin},
journal={Proceedings of the VLDB Endowment},
year={2025}
}

@inproceedings{wang2026errordetection,
title={Ensembling {LLM}-Induced Decision Trees for Explainable and Robust Error Detection},
author={Wang, Mengqi and Wang, Jianwei and Liu, Qing and Xu, Xiwei and Xing, Zhenchang and Zhu, Liming and Bain, Mike and Zhang, Wenjie},
booktitle={Proceedings of the ACM SIGKDD Conference on Knowledge Discovery and Data Mining (KDD)},
year={2026}
}

@article{zhang2026atlas,
title={ATLAS: Adaptive Text-to-SQL with Lifecycle-Aware Self-Maintaining Context},
author={Zhang, Qing and Hu, Shijing and Lu, Zhihui},
journal={Proceedings of the VLDB Endowment},
volume={19},
number={12},
pages={4838--4841},
year={2026},
publisher={VLDB Endowment}
}

@article{freire2026semantic,
title={Semantic Data Systems: From Data Management to Data Understanding},
author={Freire, Juliana},
journal={Proceedings of the VLDB Endowment},
volume={19},
number={12},
pages={4973--4980},
year={2026},
publisher={VLDB Endowment}
}

@article{tan2026biomedhop,
title={Weaving Multi-Source Evidence for Biomedical Reasoning: The {BioMedHop} Benchmark and {BioWeave} Framework},
author={Tan, Xingyu and Liu, Shiyuan and Wang, Xiaoyang and Liu, Qing and Xu, Xiwei and Yuan, Xin and Zhu, Liming and Zhang, Wenjie},
journal={arXiv preprint arXiv:2606.16211},
year={2026}
}

\end{document}